\documentclass[11pt, letterpaper]{article}

\usepackage[T1]{fontenc}
\usepackage[letterpaper, margin=1in]{geometry}
\usepackage{lmodern}
\usepackage{graphicx}
\usepackage{amssymb}
\usepackage[british]{babel} \usepackage{amsthm}
\newcounter{algorithm}
\renewcommand{\thealgorithm}{\arabic{algorithm}}
\newenvironment{algorithmbox}[1]{\refstepcounter{algorithm}\par\medskip\noindent
  \begin{minipage}{\textwidth}
  \hrule\vspace{0.45em}
  \textbf{Algorithm \thealgorithm: #1}\par\smallskip
}{\vspace{0.3em}\hrule
  \end{minipage}\par\medskip
}

\ifdefined\newcounteralias
\else
  \usepackage{thmtools}
\fi

\usepackage{amsmath, amsfonts}
\usepackage{enumitem}
\usepackage{bbm}
\usepackage{tikz}
\usepackage[colorlinks, pagebackref]{hyperref}
\def\tmp#1#2#3{\definecolor{Hy#1color}{#2}{#3}\hypersetup{#1color=Hy#1color}}
\tmp{link}{HTML}{800006}
\tmp{cite}{HTML}{2E7E2A}
\tmp{file}{HTML}{131877}
\tmp{url} {HTML}{8A0087}
\tmp{menu}{HTML}{727500}
\tmp{run} {HTML}{137776}
\def\tmp#1#2{\colorlet{Hy#1bordercolor}{Hy#1color#2}\hypersetup{#1bordercolor=Hy#1bordercolor}}
\tmp{link}{!60!white}
\tmp{cite}{!60!white}
\tmp{file}{!60!white}
\tmp{url} {!60!white}
\tmp{menu}{!60!white}
\tmp{run} {!60!white}
\usepackage{subcaption}
\usepackage{bm}
\usepackage{tikz}
\usepackage{pgfplots}
\pgfplotsset{compat=1.18}
\usepackage[nameinlink]{cleveref}

\newtheorem{theorem}{Theorem}[section]

\newtheorem{lemma}[theorem]{Lemma}
\newtheorem{fact}[theorem]{Fact}
\newtheorem{proposition}[theorem]{Proposition}

\newtheorem{remark}[theorem]{Remark}
\newtheorem{claim}[theorem]{Claim}
\usepackage{thmtools}

\crefname{claim}{Claim}{Claims}
\Crefname{claim}{Claim}{Claims}

\crefname{fact}{Fact}{Facts}
\Crefname{fact}{Fact}{Facts}

\AddToHook{cmd/appendix/before}{\crefalias{section}{appendix}} \crefname{algorithm}{Algorithm}{Algorithms}
\Crefname{algorithm}{Algorithm}{Algorithms}

\renewcommand{\vec}[1]{\boldsymbol{\mathbf{#1}}}

\DeclareMathOperator{\OPT}{OPT}

\DeclareMathOperator{\ALG}{ALG}

\DeclareMathOperator{\poly}{poly}
\newcommand{\RSG}{\phi}
\newcommand{\typeprob}{q}
\newcommand{\type}{\tau}
\newcommand{\typeset}{\Gamma}

\DeclareMathOperator{\supp}{supp}

\DeclareMathOperator*{\E}{\mathbb{E}}

\usepackage{natbib}

\usepackage[noblocks]{authblk}

\begin{document}

\title{\bfseries
An Efficient 1/4-Competitive Prophet Inequality for Subadditive Combinatorial Allocations}

\author[1]{Twan Kroll}
\author[3]{Calum MacRury}
\author[1]{Rebecca Reiffenhäuser}
\author[2]{Siddharth M. Sundaram}

\affil[1]{Institute for Logic, Language and Computation, University of Amsterdam, The Netherlands.}
\affil[2]{School of Computer Science, Georgia Tech, United States of America.}
\affil[3]{School of Industrial and Systems Engineering, Georgia Tech, United States of America.}

\date{}

\maketitle
\begin{abstract}
\noindent
In recent years, advancements have been made on the topic of online combinatorial allocation with subadditive buyers in the prophet inequality model. A breakthrough result of Correa and Cristi (STOC 2023) first established the existence of a constant (i.e., $1/6$-) competitive algorithm. This was then lifted by MacRury, Neogi, Pashkovich, Singla, Sundaram and Swamy (SODA 2027) from a purely existential result to an efficient algorithm, leaving the exact, optimal competitive ratio as the main open question.

We make progress in this regard by showing the existence of a $1/4$-competitive prophet inequality, which we accompany by an efficient $(1/4-\epsilon)$-competitive algorithm for arbitrarily small $\epsilon > 0$. We also show that no online algorithm can attain a better than $\approx 0.46$-competitive guarantee against the natural configuration linear program (LP) ex-ante benchmark. This negative result provides a separation from the class of fractionally subadditive (i.e., XOS) valuations, where a $1/2$ ex-ante guarantee is attainable.
Moreover, motivated by the $\approx0.49998$ negative result against the prophet due to Cristi and
Zhang (2026), we combine our techniques with the
XOS construction of Esfandiari and Hajiaghayi (2026) to extend
our $0.46$ upper bound to hold against the prophet benchmark. Finally, when buyers' valuations are independent and identically distributed (i.i.d.), we show no online algorithm can attain a better than $1/2$-competitive guarantee against the prophet. This provides a separation from the case of XOS i.i.d. valuations,
where Ehsani, Hajiaghayi, Kesselheim, and Singla (SODA 2018) showed that $1-1/e$ is achievable, and Esfandiari and Hajiaghayi (2026) gave the matching upper bound.

Our results have direct implications also for the strategic setting, yielding new competitive ratios and negative results for the economically important problem of online subadditive combinatorial auctions.

\end{abstract}

\thispagestyle{empty}
\newpage
\addtocounter{page}{-1}

\section{Introduction}

We consider online combinatorial allocation, where a seller holds $m$ non-identical, indivisible items, and $n$ buyers arrive one by one. Each buyer $i$ has a valuation function $v_i$ over subsets of the items, drawn independently from some publicly available distribution $\mathcal{D}_i$. On arrival of buyer $i$, $v_i$ is determined, and the online algorithm must immediately and irrevocably decide which subset $\mathrm{ALG}_i$ of the available items to allocate to $i$.
The objective is to maximise the expected welfare $\mathbb{E}\bigl[\sum_{i}v_i(\mathrm{ALG}_i)\bigr]$, where an online algorithm is \emph{$\gamma$-competitive} if, for all inputs $\mathcal D=\{\mathcal D_i\}_{i\in [n]}$, its expected welfare is at least $\gamma \cdot \mathbb{E}[\mathrm{OPT}]$, where $\mathrm{OPT}$ is the welfare of an omniscient prophet who knows all realised $v_i$ in advance. Restricted to a single item, this problem is the classic prophet inequality, where no algorithm is better than $1/2$-competitive~\cite{krengel1977semiamarts,krengel1978semiamarts}.

The achievable ratio depends crucially on the class of valuations. For fractionally subadditive or, equivalently, XOS (see~\cite{feige2006maximizing}) valuations, a superclass of submodular valuations, Feldman, Gravin, and Lucier~\cite{feldman2014combinatorial} presented an optimal $1/2$-competitive, posted-price algorithm. In this paper, we focus on the more general class of \emph{subadditive} valuations, where a monotone valuation $v$ is subadditive if
\[
  v(S\cup T)\le v(S)+v(T)\qquad\forall\, S,T\subseteq[m].
\]

Prophet inequalities for combinatorial auctions with subadditive valuations have been shown to admit a constant competitive ratio only recently, in a celebrated work by Correa and Cristi \cite{correa2023constant}. Their result left open two major questions: on the one hand, they only gave an existential proof via a fixed point theorem, not an efficient algorithmic approach. On the other hand, the paper showed a competitive ratio of $1/6$, leaving a substantial gap to the theoretical upper bound of $1/2$ inherited from the classic, single-choice problem.

Very recently, MacRury et al. \cite{macrury2026efficientalgorithmsonlinesubadditive} resolved the first question: via the problem's ex-ante configuration linear program (LP), and a recursive \emph{bundle score generator}, they developed an expected-polynomial-time $(1/6-\epsilon)$-competitive algorithm (using demand oracles) for every $\epsilon>0$, as well as a $(11/60-\epsilon)$-competitive algorithm for the simpler problem where all buyer valuations are identically distributed.
In this work, we focus on the second open question:

\begin{quote}
  \emph{Can the competitive ratio for combinatorial allocation under subadditive valuations be improved above $1/6$, and by how much? Can such improved ratios also be implemented in polynomial time? }
\end{quote}

\subsection{Our Results}
We give a positive answer to both questions. Note that our results are established with respect to the optimum of the ex-ante configuration LP, a stronger benchmark than the classic, expected value obtained by the prophet.  Here, the fractional LP solution does not necessarily correspond to a distribution over feasible assignments.

\begin{theorem}[Main Result]\label{thm:main-result} Assuming monotone, nonnegative, subadditive valuations over finite support, for every $\epsilon>0$, there exists an online algorithm for online combinatorial allocations whose expected welfare is at least a $\frac14-\epsilon$ fraction of the ex-ante prophet benchmark. Assuming access to a demand oracle for each supported valuation, the algorithm can be implemented in expected time polynomial in $n, m, 1/\epsilon$, and the total number of supported valuations.
\end{theorem}

Following the approach of~\cite{macrury2026efficientalgorithmsonlinesubadditive}, our polytime $\frac14-\epsilon$ guarantee applies to the setting
when the online algorithm only has sample access to the valuation distributions, which is important when the total number of supported valuations is large. Since we cannot solve the ex-ante configuration LP efficiently when many valuations are supported, our sample-based algorithm's guarantee holds against the \textit{prophet benchmark}, as is also the case in \cite{macrury2026efficientalgorithmsonlinesubadditive}. We note that \cite{chawla2026constantfactorsinglesampleprophetinequality} recently attained an efficient $1/240$-competitive guarantee when the algorithm only has access to a \textit{single sample} of each buyer's valuation distribution -- in contrast, we use polynomially many.

Our $1/4$-competitive algorithm uses an intuitive sharpening of Correa and Cristi's \emph{Mirror Lemma} \cite{correa2023constant}, together with a tailored score generator building on the constructive approach taken in \cite{macrury2026efficientalgorithmsonlinesubadditive}. \Cref{thm:main-result} gives the first improvement over the ratio $1/6$ of~\cite{correa2023constant} for general valuation distributions.
In contrast to ~\cite{macrury2026efficientalgorithmsonlinesubadditive}’s improved ratio for identically distributed valuations, Theorem \ref{thm:main-result} does not rely on any symmetry between buyers. Yet, in particular, it also improves upon their
$11/60$-guarantee for the special case of independent and identically distributed (i.i.d.) valuations.

Further, \Cref{thm:main-result} establishes that the optimal online algorithm for any given arrival order has a competitive ratio at least $1/4$ (since by definition, it is at least as good as any other online algorithm). As observed by Correa and Cristi~\cite[Section~7]{correa2023constant}, the optimal online algorithm can be implemented via a dominant-strategy incentive-compatible mechanism that presents each buyer with personalised, dynamic bundle prices. Therefore, our result also yields the existence of such a mechanism with competitive ratio $\geq 1/4$.
Applying the construction of \cite{krollreiffgeneralizedprophet26} additionally establishes the existence of a $1/8$-competitive mechanism under the liquid welfare benchmark, for the problem with \emph{budget-constrained} subadditive buyers.

Next, we give an impossibility establishing an upper bound strictly below \(1/2\) against the ex-ante LP benchmark,
providing a separation from the case of XOS valuations. In the XOS setting, a $1/2$ guarantee against the ex-ante LP benchmark is attainable (see \cite[Theorem 1.1 and Appendix E]{dutting2017prophetinequalitieseasystochastic}, as well as \cite[Section C]{macrury2026efficientalgorithmsonlinesubadditive} for a proof via online contention resolution schemes).

\begin{theorem}[Impossibility result]
\label{thm:negative-intro}
For the ex-ante prophet benchmark with subadditive valuations, no online algorithm
can attain a competitive ratio greater than $\rho$, with
\[
  \rho=\frac{e^3-2e+1}{2e^3-3e+2} \approx 0.460.
\]
\end{theorem}
\begin{remark}
Our construction has $k$ early buyers with additive valuations and a
final buyer whose subadditive valuation is defined by a weighted minimum
covering function. Following our initial submission, Cristi and
Zhang~\cite{cristi2026optimalcompetitiveratiosubadditive}
gave a four-buyer construction with competitive ratio slightly below
$1/2$ against the prophet benchmark. Their first three buyers have XOS
valuations, and their final valuation admits a minimum-cover
interpretation similar to ours. They also announce a stronger upper bound of
approximately $0.444211<4/9$, with a Lean formalisation in their
accompanying repository.\footnote{\url{https://github.com/GO-EPFL/subadditive-online-combinatorial-auctions}}
After seeing their four-buyer prophet construction, we observed
that our minimum covering function can be combined with the
XOS common-partition construction of Esfandiari and
Hajiaghayi~\cite{esfandiari2026prophetsecretarymatroidsxos}
to extend our upper bound of $\rho\approx0.460$ to the prophet benchmark.
We include this extension in Appendix~\ref{sec:prophet-extension}, as it
gives a fairly simple proof of the intermediate bound.
\end{remark}

Finally, if we specialise to the setting where buyers' subadditive valuations are i.i.d., we prove that no online algorithm can achieve a guarantee of more than $\frac12$ against the prophet benchmark.
This provides a separation from the case of i.i.d. XOS valuations, where a $(1-\frac1e)$-competitive online algorithm is known \cite{Ehsani2017}, and \cite{esfandiari2026prophetsecretarymatroidsxos} recently showed that this is tight.

\begin{theorem}[Impossibility result i.i.d.] When buyers have i.i.d. subadditive valuation distributions, no online algorithm can attain a competitive ratio greater than $\frac12$ against the prophet benchmark.
\end{theorem}

\subsection{Technical Overview}

\paragraph{Positive Result.} Suppose we are given an ex-ante configuration LP solution, where each LP variable $x_{i, \type, S}$ represents the probability that buyer $i$ has type $\type$ and is allocated the subset $S$. A natural approach is to independently sample a \emph{tentative bundle} for each buyer according to the induced distribution. However, a single item may be requested by several buyers' tentative bundles. Thus, to obtain ex-ante guarantees, we need to resolve the conflicts for items among buyers by carefully allocating subsets of their tentative bundles to each buyer, while maximising the amount of value preserved. For the offline setting, Feige \cite{feige2006maximizing} already showed one can achieve this while retaining a $1/2$ fraction of the value. However, this approach requires knowledge of all the buyers' valuations a priori, and cannot be directly adapted to the online setting.

\paragraph{Prior Approaches.} While not explicitly tied to working with tentative bundles, in their seminal work, Correa and Cristi \cite{correa2023constant} propose \emph{random score generators (RSGs)} as a tool to resolve conflicts in an online fashion.  A random score generator $\RSG_i$ for buyer $i$ is a map from its realised valuation to a distribution over \emph{score} vectors in $\mathbb{R}_{\ge 0}^m$.

Based on these RSGs, they define a template online algorithm which proceeds as follows. (i) Before any of the buyers arrive, a \emph{reference threshold} vector in $\mathbb{R}_{\ge 0}^m$ is drawn. The reference threshold vector $p'$ is defined by drawing a \emph{reference} valuation profile, $v_i' \sim \mathcal{D}_i$ for each $i \in [n]$, independent of the actual arrivals, drawing corresponding random score vectors $b_i' \sim \RSG_i(v_i')$, and setting $p_j' = \max_{i \in [n]}b_{ij}'$ for each item $j$. (ii) When buyer $i$ arrives in the online process with valuation $v_i$, it samples its \emph{actual} score vector $b_i \sim \RSG_i(v_i)$, and receives all those \emph{remaining} items for which its score exceeds the corresponding coordinate of $p'$.

Notice that an item is available when buyer $i$ arrives if and only if the scores of all previous buyers do not exceed the reference threshold. Thus, the set $\ALG_i$ of items allocated to buyer $i$ satisfies
\begin{equation}
\label{eq:ALG-def}
    \ALG_i
  =
  \underbrace{\{j\in[m]:b_{i,j}>p_j'\}}_
    {\text{items on which buyer $i$ wins}}
  \cap
  \underbrace{\{j\in[m]:\max_{k<i}b_{k,j}\le p_j'\}}_
    {\text{remaining items when buyer $i$ arrives}}
  =
  \{j\in[m]:b_{i,j}>p_j'\ge\max_{k<i}b_{k,j}\}.
\end{equation}
    To obtain constant-factor guarantees, prior approaches proceed in two steps:
\subparagraph{Step 1: Mirror Lemma.} The set $\ALG_i$ can be difficult to reason about analytically, due to the online decisions involved. However, Correa and Cristi further show that their class of online algorithms admits an elegant \emph{Mirror Lemma}. Essentially, the ``online'' set $\ALG_i$ can be reduced to an ``offline'' set $W_i^{(0)}$ which is much easier to analyse, up to the loss of a factor $2$. To explain where our improvements come from, we first restate its guarantee.
Draw another valuation profile, $v_i'' \sim \mathcal{D}_i$ for each $i \in [n]$ independently of the reference valuation profile and the actual arrivals. Then, draw scores $b_i'' \sim \RSG_i(v_i'')$, and set $p_j'' = \max_{i \in [n]}b_{i,j}''$ as well as
\[
    W_i^{(0)} = \{j \in [m]: b_{i,j} > \max\{p_j', p_j''\}\}.
\]
The Mirror Lemma of Correa and Cristi states that
\[
    \E[v_i(\ALG_i)] \ge \frac12 \E[v_i(W_i^{(0)})].
\]
Their proof completes the historical maximum to a full threshold with fresh scores and
uses the symmetry of the resulting two full profiles.
Notice that the set $W_i^{(0)}$ is completely determined by score vectors formed from two independent full valuation profiles and the score vector of buyer $i$, and thus does not depend on the allocations that occur before buyer $i$ arrives.

\subparagraph{Step 2: Distributional Guarantees for RSGs.} To turn this into an ex-ante guarantee, the authors of \cite{macrury2026efficientalgorithmsonlinesubadditive} combine the Correa-Cristi algorithmic template with the tentative bundle sampling approach of \cite{feige2006maximizing} to develop ``good'' RSGs. In particular, they consider RSGs which are constrained to first sample a tentative subset $X_i$ for buyer $i$ conditioned on its type $\type$ per the distribution induced by $(x_{i, \type, S})_{S \subseteq [m]}$ (see \Cref{sec:prelims}), and then set zero scores on all items outside $X_i$. As a result, every buyer $i$ only receives a subset of its tentative subset $X_i$. As long as the RSGs, constrained in this manner, are chosen such that a constant fraction of the value $\E[v_i(X_i)]$ is retained, one can obtain a constant-factor guarantee with respect to the ex-ante benchmark.
As $v_i$ is subadditive, this follows if one can cover the tentative bundle $X_i$ using a constant number of its subsets,
such that each subset has the same distribution as the set of items $\ALG_i \subseteq X_i$ allocated to $i$.

Indeed, the authors of \cite{macrury2026efficientalgorithmsonlinesubadditive} efficiently construct a collection of RSGs $(\RSG_i)_{i \in [n]}$ which ensure each $b_i$ satisfies the ``distributional equation'' $b_i \overset{d}{=} (\mathbf 1 + p')|_{X_i}$,
where $\mathbf 1 \in \mathbb{R}^m$ denotes the all $1$'s vector, $|_{X_i}$ zeroes
out the vector on the items outside of $X_i$ and $\overset{d}{=}$ denotes equality in distribution.
This can be used to show that the inequality $b_{i,j} > \max\{p_j', p_j''\}$ in the definition of $W_i^{(0)}$ turns into a competition between three i.i.d. vectors, allowing them to cover the set $X_i$ via three identically distributed subsets. Using subadditivity, this implies a $1/3$ value retention with respect to the subset $W_i^{(0)}$, and, combined with the Mirror Lemma, gives an overall factor of $1/6$.

\paragraph{Our Improvements.} We improve both steps in the analysis template above. First, we identify a sharpening of the Mirror Lemma by more carefully tracking the minimum required condition for an item to be assigned. Second, utilising our improved mirror lemma, we show the existence of RSGs satisfying a distributional equation that directly incurs a further loss of only a factor $1/2$, rather than $1/3$.

\subparagraph{Step 1: Sharpened Mirror Lemma.} In their original proof, Correa and Cristi complete the historical maximum into a full maximum of $n$ independent draws of the buyers' scores; by monotonicity, this can only decrease the value of the retained set. We improve this step by avoiding the completion of the historical maximum, instead preserving its structure
while also adjusting the \emph{winning condition} for an item in a way that just suffices to retain the original factor of $1/2$.
Concretely, using the notation above, we introduce the \emph{effective} threshold
\[
    \Theta_{i, j} = \min \{\{p_j': p_j' \ge \max_{k<i}b_{k, j}''\} \cup \{p_j'': p_j'' \ge \max_{k<i}b_{k, j}'\}\}.
\]
Set
\[
    W_i^{(1)} = \{j \in [m]: b_{i,j} > \Theta_{i,j}\}
\]
With this, we prove the following Sharpened Mirror Lemma:
\[
    \E[v_i(\ALG_i)] \ge \frac12 \E[v_i(W_i^{(1)})].
\]
We emphasise here that this improvement holds for the online algorithmic template introduced by \cite{correa2023constant}, i.e., for any choice of RSGs. Observe that for the same random choice of $b_i', b_i''$ for all $i \in [n]$, we have the relation $\Theta_{i, j} \le \max\{p_j', p_j''\}$, and thus, under this coupling, $W_i^{(0)} \subseteq W_i^{(1)}$. In this sense, this sharpening is a true improvement of the Mirror Lemma.

\subparagraph{Step 2: Improved Distributional Guarantees.} A priori, it is unclear whether the Sharpened Mirror Lemma can lead to an improved competitive ratio. To obtain an ex-ante guarantee, we still need to illustrate the existence of RSGs that satisfy a desirable distributional equation. For this, we again adopt the tentative-bundle approach. That is, we consider RSGs that, for buyer $i$ with type $\type$, are constrained to placing non-zero scores only for items within the tentative subset $X_i$ sampled from the distribution induced by the LP solution $(x_{i, \type, S})_{S \subseteq [m]}$.

To obtain the improved factor of $1/4$, it suffices to illustrate the existence of RSGs that satisfy the following distributional equation:
\[
b_i \overset{d}{=} (\mathbf 1 + \Theta_i)|_{X_i}.
\]
Given this, the inequality $b_i > \Theta_i$ in the definition of $W_i^{(1)}$ turns into a competition between two i.i.d. vectors, yielding a covering of $X_i$ via two identically distributed subsets. Again, using subadditivity, this implies the desired $1/2$ value retention guarantee with respect to $W_i^{(1)}$, which when combined with the Sharpened Mirror Lemma gives the overall factor of $1/4$.

While we ultimately show that this distributional equation has a solution when the item constraints of the LP are dampened by a factor $0 < \theta < 1$ arbitrarily close to $1$, it is convenient to first explicitly modify the support of the RSGs to be constrained within some appropriately chosen cap $N \in \mathbb{N}$. Then, using a fixed point argument, we prove the existence of RSGs satisfying the modified distributional equation
\begin{equation}
    \label{eq:theta-dist-eq}
    b_i \overset{d}{=} \bigl(\min\{N\mathbf 1,\mathbf 1 + \Theta_i \}\bigr)|_{X_i}.
\end{equation}
We must then separately argue that the value lost due to explicitly capping the scores at a maximum of $N$ can be absorbed into the final error factor $\epsilon$. For this, we show that the distribution of the effective threshold has a decaying tail: the probability that it exceeds a value $h \in \mathbb{N}$ decays as $h$ increases.

\paragraph{Vanishing Cap Error.} Our vanishing cap argument applies to any RSG which satisfies \eqref{eq:theta-dist-eq}. Making this assumption, let $Q_j(h)$ be the expected number of buyers that reach a score of at least $h$ for item $j\in [m]$. The error introduced by capping is $\sum_{j\in [m]}Q_j(N)^2$ and the factor of $\frac14$ then follows immediately if each $Q_j(N)$ goes to $0$ as $N$ tends to infinity. To this end, we prove that each $Q_j(N)$ decays  as $N$ goes to $\infty$ -- in fact, we show that it even decays exponentially in $N$. A sufficient condition for this is to show that there is a universal constant $c > 0$ such that for any $j\in [m]$ and $1\leq h <N$, the following inequality holds:
$$Q_j(h)-Q_j(h+1)\geq c \cdot Q_j(h)(1-Q_j(h)).$$
Now, let $j\in [m]$ be arbitrary. To determine this constant $c$, we let $q_{ij}(h)$ be the probability that buyer $i$ has a score of at least $h$ for item $j$. Next, we let $\alpha_{ij}(h)$ be the probability that all buyers prior to buyer $i$ have a score less than $h$, and $s_j(h)$ be the probability that \textit{all} buyers have a score less than $h$. Then, we track the probability that at least one buyer reaches a score of at least $h$ and that the first such buyer is $i$ or arrives later. We use $f_{ij}(h)$ to denote this probability. Observe that $f_{ij}(h)=\alpha_{ij}(h)-s_j(h)$. The difference in this probability from $i$ to $i+1$ is exactly the probability that buyer $i$ is the first buyer to reach a score of $h$ or higher. This clearly decomposes into two probabilities: first, the probability that the score of buyer $i$ is exactly $h$, and second, the probability that the score of buyer $i$ is at least $h+1$. The former we call \emph{buyer $i$ not overshooting $h$} and the latter we call \emph{buyer $i$ overshooting $h$}. Symbolically:
\begin{equation}\label{eq:three-quantities}\underbrace{f_{ij}(h)-f_{(i+1)j}(h)}_{\text{buyer $i$ is first to score $\ge h$}}=\underbrace{\alpha_{ij}(h)(q_{ij}(h)-q_{ij}(h+1))}_{\text{not overshooting $h$}}+\underbrace{\alpha_{ij}(h)q_{ij}(h+1)}_{\text{overshooting $h$}}.\end{equation}
This gives us three related quantities: the probability that the first buyer to reach a score of $h$ is buyer $i$, the probability buyer $i$ does not overshoot $h$, and the probability buyer $i$ does overshoot $h$, respectively. The sum of the first term on the RHS in Equation~\eqref{eq:three-quantities} over all buyers is upper bounded by $Q_j(h)-Q_j(h+1)$, which is the term we are interested in lower bounding.

To do so, we provide an additional upper bound on the probability that buyer $i$ overshoots $h$ in terms of $f_{ij}(h)$. After applying this upper bound to Equation~\eqref{eq:three-quantities}, we get a discrete inequality relating the decay of $f_{ij}(h)$ to itself. For each buyer $i$, we define a point $t_i\in [0,1]$ and interpolate the points $(t_i,f_{ij}(h))_{i\in [n]}$ to obtain a piecewise linear function $f:[0,1]\to \mathbb R_{\geq 0}$ with $f(0)=1-s_j(h)$, and $f(1) = 0$. This transforms the discrete inequality into a differential inequality of the form: $$f'(t)\geq g_1(t)f(t)+g_2(t)-k(t).$$
The functions $g_1$ and $g_2$ are piecewise constant and, in the
nontrivial case, positive and negative, respectively. Moreover,
they depend on the overshooting bound that is applied to the RHS of Equation~\eqref{eq:three-quantities}. The function $k$ is also piecewise constant and non-negative, and comes
from the non-overshooting term in Equation~\eqref{eq:three-quantities}.
Moreover, it satisfies
$\int_0^1 k(t)\,dt = Q_j(h)-Q_j(h+1)$. In other words, to derive a good lower bound on $Q_j(h)-Q_j(h+1)$, it suffices to show that the contribution of $k$ to the overall decay of $f$ is non-negligible.

To this end, we introduce a new differential equation $y'(t)=g_1(t)y(t)+g_2(t)$ with the initial condition $y(0)=1-s_j(h)=f(0)$. In other words, both $y$ and $f$ start from the same initial value. However, the difference in their decay depends on the non-overshooting term $k(t)$. The function $f$ satisfies $f(1)=0$, so if $y(1)>0$, then, intuitively, the non-overshooting term cannot have had a negligible contribution to the decay of $f$. To explicitly quantify this difference in terms of $k(t)$, we use the integrating factor method (i.e., Gr\"{o}nwall's inequality \cite{gronwall1919}), which is a standard way to compare solutions of two related differential equations/inequalities. Then, we separately argue that $y(1) > 0$, which forces $Q_j(h)-Q_j(h+1) = \int_0^1k(t)dt$ to not be too small, giving us the desired lower bound and constant $c\approx 7.34\cdot 10^{-4}$.

\paragraph{Efficient Algorithm.} Inspired by the recursive construction of \cite{macrury2026efficientalgorithmsonlinesubadditive}, we also give a recursive construction of the RSGs satisfying the distributional equation \eqref{eq:theta-dist-eq}, which we show has expected running time polynomial in the input parameters and $2^N$.
As mentioned in the discussion on the vanishing cap error, we show that the RSGs satisfying \eqref{eq:theta-dist-eq} have exponentially decaying tails. More specifically, the quantity $Q_j(h)$, which is the expected
number of buyers whose score for item $j$ is at least $h$, decays exponentially in $h$, i.e., at a rate of $e^{-\Omega(h)}$.
This admits a choice of $N$ that is logarithmic in the input parameters, thus yielding an algorithm that runs in expected polynomial time.

\paragraph{Ex-ante Negative Result.}
For the negative result, we construct an input with $k+1$ buyers for each
integer $k\ge2$, and then take $k\to\infty$.
We use a hypergraph $H=(U,M)$ on $|U|=k^2$ vertices, whose edges are all
$k$-element subsets of $U$. The edges are the items of the online input,
so $m=|M|=\binom{k^2}{k}$, and buyer $i$ receives a bundle
$S_i\subseteq M$ of edges.

The first $k$ \emph{early} buyers are i.i.d. Each has the trivial zero valuation with probability $1/k$; otherwise, its type
is a uniformly drawn vertex $r\in U$, and it is interested only in edges incident to $r$, denoted by $\delta_H(r)$, which we call a \textit{star} subgraph.
Specifically, it additively values each edge $e \in \delta_H(r)$
at one, and every other edge at zero. Independently, the
final buyer has the scaled valuation $k \cdot g$ with probability $1/k$, and
zero valuation otherwise, for an appropriately chosen subadditive function $g$.

Fix an online algorithm, and assume without loss of generality that early
buyers receive only edges they value; we call such allocations
\emph{useful}. Let $D\subseteq M$ be the union of the early buyers'
allocations. Their welfare is exactly $|D|$, while, conditional on $D$,
the final buyer's expected contribution is at most $g(M\setminus D)$.
Thus, the algorithm's total conditional expected welfare is at most
$|D|+g(M\setminus D)$. We construct $g$ so that, uniformly over all $D$
arising from useful early allocations,
\begin{equation}
\label{eq:welfare-upper-bound}
  |D|+g(M\setminus D)
  \le m\left(1-\frac{2}{e^2}+\frac{1}{e^3}+o(1)\right),
\end{equation}
while
\begin{equation}
\label{eqn:ex-ante-intro}
  g(M)\ge m\left(1-\frac{3}{e^2}+\frac{2}{e^3}-o(1)\right),
\end{equation}
where both error terms depend only on $k$ and vanish as $k\to\infty$.
In contrast to an online allocation, the ex-ante LP can assign every
nonzero type its full desired bundle, giving the optimal value
$(1-1/k)m+g(M) \ge m(2-\frac{3}{e^2}+\frac{2}{e^3} - o(1))$, after applying \eqref{eqn:ex-ante-intro}. Dividing \eqref{eq:welfare-upper-bound} by this lower bound  yields
\[
  \rho=\frac{e^3-2e+1}{2e^3-3e+2}\approx0.460
\]
on the achievable expected welfare fraction against the ex-ante LP benchmark
as $k \rightarrow \infty$.

We construct $g$ by imposing upper bounds on the values of certain
bundles, together with $g(\{e\})\le1$ for every edge $e$. These bounds ensure the welfare upper bound
\eqref{eq:welfare-upper-bound} holds for every useful early allocation. Since we
simultaneously want $g(M)$ to be large, we take the pointwise largest monotone subadditive function respecting these bounds.
This function has a \emph{weighted minimum-cost covering representation}
on the edges of $H$. The main combinatorial task is to show that
\emph{every cover of the full edge set $M$ remains sufficiently expensive},
thereby proving the lower bound on $g(M)$. The details appear in
\Cref{sec:exante-two-step}.

\paragraph{Prophet Negative Results.}
To extend our ex-ante construction to the prophet benchmark, we replace
the additive early buyers with i.i.d.\ XOS buyers. On our previous hypergraph-based online input, the ex-ante benchmark achieves welfare of roughly $m$ on the first $k$ early buyers; however, the prophet benchmark does a constant factor worse. Thus, we consider another hypergraph $H=(U,M)$, where each arriving early buyer's type now specifies a collection of stars $(\delta_{H}(r))_{r \in T}$ for $T \subseteq U$. The buyer then values the edges of each star $\delta_{H}(r)$ additively as before, yet gets to take the maximum over all $r \in T$. These valuations are thus XOS, and since the prophet learns all the types of the $k$ arriving early buyers, it can select $k$ stars which partition the edges $M$, thereby getting early welfare $m$. In contrast, any online algorithm must make decisions online, and so by choosing $H$ appropriately, its chosen stars will typically have overlapping edges, constraining its early welfare to be at most $(1- 1/e)m$
as $k \rightarrow \infty$. This part of the argument is not new, as it is effectively the XOS common-partition construction of ~\cite[Section~9]{esfandiari2026prophetsecretarymatroidsxos}, which gives a $1-1/e$ upper bound for i.i.d.\ XOS valuations. Moreover, similar ideas
can be traced back to the product partition system used in
Feige~\cite[proof of Theorem~5.3]{feige1998threshold},
and the communication lower bound of Dobzinski, Nisan, and
Schapira~\cite[proof of Theorem~4.3]{Dobzinski2010approxalgos}. So, the main modification is in selecting a subadditive valuation for the final buyer. This is done and analysed in almost exactly the same
way as in the ex-ante case.  We provide the details in \Cref{sec:prophet-extension}.

Finally, when the buyers'  subadditive valuations are i.i.d., we prove that no online algorithm can attain a competitive ratio better than $1/2$ against the prophet benchmark. The construction replaces the XOS valuations of the common-partition construction
from~\cite[Section~9]{esfandiari2026prophetsecretarymatroidsxos} with
the subadditive valuations from~\cite[proof of Theorem~4.1]{Dobzinski2010approxalgos}, scaled by $1/2$.
We give the proof in Appendix~\ref{sec:iid-subadditive-upper-bound}.

\subsection{Related Work}\label{sec:relatedwork}

\paragraph{Prophet inequalities.}
For the classic single-choice prophet inequality, a simple threshold rule was shown to achieve an optimal competitive ratio of $1/2$, i.e., the rule guarantees, in expectation, half the expected hindsight maximum~\cite{krengel1977semiamarts,krengel1978semiamarts,samuelcahn1984threshold}.
 Prophet inequalities have  been established for a wide range of settings where more than one online element can be selected according to given feasibility rules. Some prominent examples are matroid constraints~\cite{kleinberg2012matroid}, polymatroid constraints~\cite{DuettingPolymatroid15}, matching constraints~\cite{alaei_2012,GravinBipartite19,ezra2020online}, knapsack constraints~\cite{jiang2023tight}, and combinatorial objectives under general downward-closed constraints~\cite{RubinsteinS17}.

 Since many prophet inequalities are purely threshold based, they naturally translate into posted-price mechanisms in strategic settings, making them an important tool in truthful mechanism design. For online combinatorial auctions with XOS valuations, posted-price mechanisms retain the optimal competitive ratio of $1/2$ from the single-choice problem~\cite{feldman2014combinatorial,dutting2017prophetinequalitieseasystochastic}.  For subadditive valuations, D\"utting, Kesselheim, and Lucier~\cite{dutting2020log} give an $\Omega(1/\log\log m)$-competitive mechanism via static item prices, but whether constant factors can be achieved via item pricing remains open~\cite{correa2023constant,macrury2026efficientalgorithmsonlinesubadditive}. When the subadditive valuations are deterministic, posted bundle prices are known to obtain half of the optimal welfare~\cite{feldman2013combinatorial}. For i.i.d. buyers with XOS valuations, \cite{esfandiari2026prophetsecretarymatroidsxos} prove that no online algorithm can achieve in expectation more than a $1-1/e$ fraction of the expected offline optimal welfare, matching the guarantee of \cite{Ehsani2017}. As explained in~\cite[Section~9.3]{esfandiari2026prophetsecretarymatroidsxos},
this upper bound also follows from the known-i.i.d.\ coverage-welfare
bound of Udwani and Wajc~\cite[Theorem~1.2]{udwani2026online}, using the
coverage-to-XOS transformation of Chawla and
Dang~\cite[Appendix~D]{chawla2026single}.

\paragraph{Online contention resolution schemes.}
Contention resolution schemes, introduced by Chekuri, Vondr\'ak, and Zenklusen~\cite{ChekuriVZ14}, are motivated e.g. by randomised rounding in welfare maximisation~\cite{Dobzinski2010approxalgos,feige2006maximizing,FeigeV10}.  With their extension to ordered~\cite{GuptaN13} and online settings~\cite{feldman2015online,adamczyk2018random,lee2018optimal, fu_2021, jiang2023tight, brubach2024offline, PollnerRSW24,macrury2025random, MacRuryMa2024}, \emph{online} contention resolution schemes (OCRS) have become standard tools for the design of prophet inequalities. For XOS valuations, item-wise OCRS for rounding the configuration LP yield state-of-the-art competitive ratios, see~\cite{feige2006maximizing, chawla2025,macrury2026efficientalgorithmsonlinesubadditive}. For subadditive valuations, separate guarantees per item do \textit{not} suffice for constant approximation ratios,  unless constraints are placed
on how many items each buyer desires (see $d$-bounded online combinatorial auctions \cite{correa2023optimal, MaMZ26Network}). This motivates score-based approaches as in~\cite{correa2023constant,macrury2026efficientalgorithmsonlinesubadditive} and this work, which assign \emph{correlated} scores to the items in a buyer's tentative bundle.

\paragraph{Subadditive welfare maximisation.}
Dobzinski, Nisan, and Schapira~\cite{Dobzinski2010approxalgos} initiated the study of approximation algorithms for combinatorial auctions with subadditive buyers, and Feige~\cite{feige2006maximizing} gave a polynomial-time $(2+\epsilon)$-approximation using demand queries, as was recently recovered by~\cite{macrury2026efficientalgorithmsonlinesubadditive} via bundle score generators. Subadditive valuations are investigated w.r.t. a multitude of other settings and objectives. For maximising Nash social welfare, a constant-factor approximation is known~\cite{dobzinski2024nsw}. For maximin share allocations, an $O(\log\log n)$-approximation was shown to exist by~\cite{Feige26} building upon \cite{SeddighinS25}.
The concept of \emph{mirroring}, where a bidder approximately best responds by imitating the bid distribution of their competitors, and similar arguments have been employed in simultaneous auctions~\cite{feldman2013simultaneous},  Bayesian mechanism design~\cite{BeiCGL17}, budget-feasible mechanism design~\cite{neogi2024budget}, and (as is the case here) online combinatorial allocation~\cite{correa2023constant,macrury2026efficientalgorithmsonlinesubadditive}. Finally, the natural class of subadditive valuations plays a central role in algorithmic mechanism design,  for instance truthful welfare maximisation~\cite{ Dobzinski-Approx07, assadi2021improved}, revenue maximisation~\cite{RW-EC15, CZ-STOC17, CW-FOCS23}, and procurement under budget feasibility constraints as introduced in~\cite{ Singer10}, see~\cite{neogi2024budget, NeogiPS25}.

\section{Preliminaries}
\label{sec:prelims}

\paragraph{Model.}
We study the problem of allocating a set $[m]$ of items to a set $[n]$ of buyers that arrive online in a known adversarial fixed order. We index buyers by their arrival order. Each buyer $i\in [n]$ has a valuation $v_i:2^{[m]}\to\mathbb{R}_{\geq0}$ drawn independently
from a publicly known distribution $\mathcal D_i$. Throughout, we assume that each $\mathcal D_i$ is finitely supported
on normalised, monotone, subadditive valuations, i.e., for all $T,S\subseteq [m]$:
\[ v_i(\varnothing)=0, \qquad T\subseteq S  \;\Longrightarrow \; v_i(T)\leq v_i(S), \qquad
  v_i(S\cup T)\leq v_i(S)+v_i(T)
\]
for all $v_i\in \supp \mathcal D_i$.

With probability $q_{i,\tau}$, the realised valuation is $v_{i,\tau}$. We refer to
$\tau$ as the type of buyer $i$, and write $\Gamma_i$ for the set of possible types of buyer $i$;
thus,
\[
  \Pr_{v_i\sim\mathcal D_i}[v_i=v_{i,\tau}]=q_{i,\tau}
  \qquad\text{for each }\tau\in\Gamma_i.
\]

Upon the arrival of buyer $i$, the algorithm observes the realised type $\tau$, equivalently the valuation $v_{i,\tau}$, and must immediately and irrevocably allocate to buyer $i$ a subset $\ALG_i$ of the remaining items. The algorithm's goal is to maximise the expected welfare $\E[\sum_i v_i(\ALG_i)]$.

Let $(\OPT_i)_{i\in[n]}$ denote the random optimal allocation in hindsight, and use the shorthand
$\E[\OPT]:=\E[\sum_i v_i(\OPT_i)]$. An online algorithm has competitive factor $\gamma$ if its
expected welfare is at least $\gamma\E[\OPT]$.

\paragraph{Computational access.}
The distributions $\mathcal D_i$ are known explicitly through their finite supports and
probabilities. In preprocessing, the algorithm has demand-oracle access to every valuation
$v_{i,\tau}$ in the support. When buyer $i$ arrives, its realised type is revealed. All running-time
statements are measured in $n$, $m$, the total number of types $\sum_{i\in [n]} |\Gamma_i|$, the relevant accuracy
parameters, and the encoding lengths of the numerical data. Computational claims use the standard rational-input oracle model.

\paragraph{Ex-ante configuration LP.}Here, we formally describe the ex-ante LP.

For a parameter $\theta\in[0,1]$ (think of $\theta$ being very close to $1$), consider the standard ex-ante
configuration LP, denoted $\mathrm{LP(\theta)}$:
\begin{align} \label{lp:subadditive}
\tag{$\mathrm{LP(\theta)}$}
\max \quad
& \sum_{i\in[n]} \sum_{\tau\in\Gamma_i} \sum_{\varnothing\ne S \subseteq[m]} x_{i,\tau,S} \cdot v_{i,\tau}(S) \notag \\
\text{s.t.} \quad
& \sum_{\varnothing\ne S\subseteq[m]} x_{i,\tau,S} \le \typeprob_{i,\tau}
    && \forall i\in[n],\ \tau\in\Gamma_i, \label{eq:subadd-lp-type}\\
& \sum_{i \in [n]}\sum_{\tau\in\Gamma_i} \sum_{S \ni j} x_{i,\tau,S} \le \theta
    && \forall j\in[m], \label{eq:subadd-lp-marginal}\\
& x_{i,\tau,S} \ge 0
    && \forall i\in[n],\ \tau\in\Gamma_i,\ \varnothing\neq S\subseteq[m]. \notag
\end{align}

Let $\mathrm{LP(\theta)}^*$ denote the optimal value of this linear program and $\mathrm{LP(1)}^*$ be the ex-ante benchmark. Note that for every $0<\theta<1$, $\mathrm{LP(\theta)}^*\geq \theta \mathrm{LP(1)}^*\geq \theta \E[\OPT]$.

Although the LP has exponentially many variables, a solution can be computed using demand-oracle access via dual separation and the ellipsoid method to return a polynomial-support primal solution
\cite{nisan2007algorithmic,dutting2017prophetinequalitieseasystochastic}.
As usual, one may compute a
$(1-\eta)$-approximate solution in time polynomial in the input size and
$\log(1/\eta)$; this only changes our final guarantees by a factor of $1-\eta$. As our final guarantee is stated with a slack parameter $\epsilon$, we can absorb this approximation into the $\epsilon$ with only a further $\poly(1/\epsilon)$ loss in the running time. So, we suppress this approximation issue and write as though the exact LP solutions are available.

These observations are summarised in the following fact.

\begin{fact}
\label{fact: LP-OPT}
For every $\theta\in[0,1]$, we have
    $\mathrm{LP(\theta)}^* \ge \theta\,\E[\OPT]$.
Moreover, for any $1>\eta>0$, a polynomial-support $(1-\eta)$-approximate
solution to \ref{lp:subadditive} can be computed in time polynomial in
$n$, $m$, $\sum_i|\typeset_i|$, and $\log(1/\eta)$, given demand-oracle
access to every valuation $v_{i,\type}$.
\end{fact}

An immediate consequence of the fact is that any $\theta$-approximate guarantee with respect
to the ex-ante benchmark transfers to a $\theta$-approximate guarantee with respect to the
offline optimum $\E[\OPT]$. Throughout, we choose optimal LP solutions with polynomial support
and polynomial encoding length, as discussed above.

Given a feasible solution $\overline{x}$ to~\eqref{lp:subadditive},
we define a conditional tentative-bundle distribution
$\mu_{i,\tau}$ for each buyer $i$ and type $\tau\in\Gamma_i$ by
\begin{equation}
\label{eq:mu-conditional}
  \mu_{i,\tau}(A)
  :=
  \begin{cases}
    \displaystyle\frac{\overline{x}_{i,\tau,A}}{q_{i,\tau}},
      &A\ne\varnothing,\\[1ex]
    \displaystyle 1-
      \frac{\sum_{R\ne\varnothing}\overline{x}_{i,\tau,R}}
           {q_{i,\tau}},
      &A=\varnothing.
  \end{cases}
\end{equation}
These are probability distributions by
\eqref{eq:subadd-lp-type}, since $q_{i,\tau}>0$.
When buyer $i$ has realised valuation $v_{i,\tau}$, its tentative
bundle is sampled as $X_i\sim\mu_{i,\tau}$.

Drawing the valuation from $\mathcal D_i$ and then sampling its
tentative bundle according to~\eqref{eq:mu-conditional} induces
the unconditional bundle distribution
\begin{equation}
\label{eq: mu_def}
  \mu_i(A)
  :=\sum_{\tau\in\Gamma_i}q_{i,\tau}\mu_{i,\tau}(A)
  =
  \begin{cases}
    \displaystyle\sum_{\tau\in\Gamma_i}\overline{x}_{i,\tau,A},
      &A\ne\varnothing,\\[1ex]
    \displaystyle 1-
      \sum_{\tau\in\Gamma_i}\sum_{R\ne\varnothing}
        \overline{x}_{i,\tau,R},
      &A=\varnothing.
  \end{cases}
\end{equation}
In particular, for every nonempty $A$,
$\Pr[v_i=v_{i,\tau},X_i=A]=\overline{x}_{i,\tau,A}$.
Thus the conditional sampling rule preserves the LP's objective:
\begin{equation}
\label{eq:tentative-bundle-value}
  \sum_{i\in[n]}\E[v_i(X_i)]
  =
  \sum_{i\in[n]}\sum_{\tau\in\Gamma_i}
  \sum_{A\ne\varnothing}
    \overline{x}_{i,\tau,A}v_{i,\tau}(A).
\end{equation}
By~\eqref{eq:subadd-lp-marginal}, the unconditional distributions
satisfy
\begin{equation}
\label{eq:alpha-sub-critical}
  \sum_{i\in[n]}\Pr_{L_i\sim\mu_i}[j\in L_i]
  =
  \sum_{i\in[n]}\sum_{\tau\in\Gamma_i}
  \sum_{A\ni j}\overline{x}_{i,\tau,A}
  \le\theta
  \qquad\text{for every }j\in[m].
\end{equation}
This property is called \emph{$\theta$-subcriticality}
in~\cite{macrury2026efficientalgorithmsonlinesubadditive}.

\section{The Improved Mirror Lemma}

\paragraph{Correa-Cristi's Mirror Lemma.} For completeness, we formally restate the online algorithm of Correa and Cristi~\cite{correa2023constant},
which admits a $1/6$ welfare
guarantee for appropriately generated scores. A random score generator (RSG) for buyer $i$ is a randomised map
\[
  \RSG_i:\operatorname{supp}(\mathcal D_i)
  \longrightarrow\Delta(\mathbb R_{\ge0}^{m}),
\]
where $\Delta(X)$ denotes the set of probability distributions on $X$. It takes the
realised valuation as input and outputs a vector of nonnegative scores. Crucially, the scores
may be arbitrarily correlated across items.

The algorithm proceeds as follows:
\begin{enumerate}
  \item \textbf{Preprocessing.} Before any buyer arrives, independently draw $v_k'\sim\mathcal D_k$
  for every $k\in[n]$, and then independently draw
  $b_k'\sim\RSG_k(v_k')$. Define the reference threshold
  $p_j'=\max_{k\in[n]}b_{k,j}'$.
  \item \textbf{Online Arrivals.} When buyer $i$ arrives with valuation $v_i$, independently draw
  $b_i\sim\RSG_i(v_i)$ and let $S_i=\{j:b_{i,j}>p_j'\}$.
  Allocate $\ALG_i=S_i\cap R_i$, where $R_i$ is the set of remaining items when buyer $i$ arrives.
\end{enumerate}
All reference samples are independent of all actual valuations and scoring calls.
The maximum of an empty set is interpreted to be $0$. An item is sold before buyer $i$ arrives
if and only if an earlier score strictly exceeded its reference threshold. Thus, defining the \emph{prefix maximum} as
\begin{equation}
    \label{eq:actual-prefix-max}
      H_{i,j}=\max\bigl(\{0\}\cup\{b_{k,j}:k<i\}\bigr),
\end{equation}
we have
\begin{equation}\label{eq:cc-allocation}
  R_i=\{j:p_j'\ge H_{i,j}\},\qquad
  \ALG_i=\{j:b_{i,j}>p_j'\ge H_{i,j}\}.
\end{equation}

For comparison with our improvement, we recall the mirror lemma of \cite{correa2023constant}. For convenience, we introduce the notion of \emph{score profiles}. Let a \emph{score profile} $Y = (Y_i)_{i \in [n]}$ with $Y_i \in \mathbb{R}^m$ for all $i\in [n]$ be a collection of $n$ score vectors.
For any nonnegative score profile $Y$, write the full maximum as
\[
  p_j(Y)=\max_{k\in[n]}Y_{k,j}
\]

\begin{fact}[Mirror Lemma of \cite{correa2023constant}]
\label{lemma:mirror-lemma-0}
Fix a buyer $i$. Let $b'=(b_k')_{k\in[n]}$ be the reference score
profile. Independently of the actual process and the reference profile $b'$,
generate a second score profile $b''=(b_k'')_{k\in[n]}$
by independently drawing $v_k''\sim\mathcal D_k$ and
$b_k''\sim\RSG_k(v_k'')$ for each $k\in[n]$.
Let
\[
  W_i^{(0)}=\{j:b_{i,j}>\max\{p_j(b'),p_j(b'')\}\}.
\]
Then
\[
  \E[v_i(\ALG_i)]\ge\frac12\E[v_i(W_i^{(0)})].
\]
\end{fact}

The power of this lemma arises from the fact that a set defined by the online decision, $\ALG_i$, can be replaced with a set defined by just offline draws of scores, $W_i^{(0)}$, up to the loss of a factor of $2$. Observe that the quantity $\max\{p_j(b'), p_j(b'')\}$ is completely determined by score profiles $b'$ and $b''$. Thus, the set $W_i^{(0)}$ is much more convenient to reason about, as one can effectively circumvent considering the interaction of the set allocated to buyer $i$ with the past allocations.

Their proof of the mirror lemma proceeds by completing the prefix maximum $H_{i, j}$ into a full maximum, i.e., the maximum of $n$ independent draws of the buyers' scores. Since the order of buyers can be arbitrary, this is a natural step in the sense that no immediate guarantees can be given on the expected difference in maximum between the actual history and a full-length sample (essentially what fuels the improvement of \cite{macrury2026efficientalgorithmsonlinesubadditive} for i.i.d. valuations).  Considering the full-length sample can only decrease the value of the resulting set by monotonicity.
Our refinement avoids this loss by retaining the prefix maxima
and tracking their comparisons with the reference thresholds.
This yields a smaller effective threshold while preserving
the factor-$1/2$ value comparison.

\paragraph{Improving the Mirror Lemma.} Our sharpened mirror argument compares buyer $i$'s score with
an effective threshold which is again determined by two score profiles, but is now more carefully defined by taking into account the prefix maximum.
For any nonnegative score profile $Y$, write the prefix maximum as
\[
  H_{i,j}(Y)=\max\bigl(\{0\}\cup\{Y_{k,j}:k<i\}\bigr).
\]
For any two nonnegative score profiles $Y^0, Y^1$, define the \emph{effective threshold} $\Theta_i(Y^0,Y^1)$ coordinatewise as
\begin{equation}
    \label{eq:effective-threshold}
    \Theta_{i,j}(Y^0,Y^1)
  =\min\Bigl(
     \{p_j(Y^0):p_j(Y^0)\ge H_{i,j}(Y^1)\}
     \cup
     \{p_j(Y^1):p_j(Y^1)\ge H_{i,j}(Y^0)\}
   \Bigr).
\end{equation}
We refer to $p_j(Y^0)$ and $p_j(Y^1)$ as the two \emph{candidates}.
For $r\in\{0,1\}$, the candidate $p_j(Y^r)$ is \emph{eligible} if
$p_j(Y^r)\ge H_{i,j}(Y^{1-r})$. Thus,
$\Theta_{i,j}(Y^0,Y^1)$ is the minimum among the eligible candidates.

\begin{lemma}[Sharpened mirror lemma]
\label{lem:sharpened-mirror}
Fix a buyer $i$. Let $b'=(b_k')_{k\in[n]}$ be the reference score
profile.
Independently of the actual process and the reference profile
$b'$, generate a second score profile $b''=(b_k'')_{k\in[n]}$
by independently drawing $v_k''\sim\mathcal D_k$ and
$b_k''\sim\RSG_k(v_k'')$ for each $k\in[n]$. Using
$\Theta_i(b',b'')$ as defined
in~\eqref{eq:effective-threshold}, let
\[
  W_i^{(1)}=\{j:b_{i,j}>\Theta_{i,j}(b', b'')\}.
\]
Then
\[
  \E[v_i(\ALG_i)\mid v_i]
  \ge\frac12\E[v_i(W_i^{(1)})\mid v_i].
\]
\end{lemma}

\emph{Remark.} The larger of the two candidates $p_j(b')$ and $p_j(b'')$ is always
eligible in~\eqref{eq:effective-threshold}. Thus $\Theta_{i,j}(b', b'')$ is well-defined and
at most $\max\{p_j(b'),p_j(b'')\}$. In particular,
$W_i^{(0)}\subseteq W_i^{(1)}$ when the two comparisons use the same
score profiles. The sharpened lemma retains the factor
$1/2$ while comparing against a larger set, for every choice of RSGs.

\begin{proof}
Condition on $v_i$, and write $v$ and $b$ for the
resulting valuation and score vector of buyer $i$. Define
\[
  S'=\{j:b_j>p_j(b')\ge H_{i,j}(b'')\},
  \qquad
  S''=\{j:b_j>p_j(b'')\ge H_{i,j}(b')\}.
\]
The reference profiles and the actual scores of earlier buyers
are independent of $v_i$. The prefix maximum
$H_i(b'')$ has the same distribution as the actual prefix
maximum $H_i$ defined in \eqref{eq:actual-prefix-max} and is independent of $p(b')$.
Thus, by~\eqref{eq:cc-allocation}, $S'$ has the conditional
distribution of $\ALG_i$, that is,
\begin{equation}
\label{eq:s-prime-dist}
    \E[v_i(S')|v_i] = \E[v_i(\ALG_i) \, | \, v_i].
\end{equation}
Also, since $b'$ and $b''$ are i.i.d.,
and are independent of $v_i$, exchanging them gives
\begin{equation}
\label{eq:s-double-prime-dist}
    \E[v_i(S'')|v_i] = \E[v_i(S')|v_i].
\end{equation}
An item $j$ belongs to $S'\cup S''$ exactly when $b_j$
exceeds at least one eligible candidate in the definition of
$\Theta_{i,j}(b',b'')$, or equivalently their minimum.
Therefore $S'\cup S''=W_i^{(1)}$ pointwise. Combining \eqref{eq:s-prime-dist} and \eqref{eq:s-double-prime-dist} and using the subadditivity of $v_i$, we obtain
\[
  \begin{aligned}
    2\E[v_i(\ALG_i)\mid v_i]
    &=\E[v_i(S')+v_i(S'')\mid v_i]\\
    &\ge\E[v_i(W_i^{(1)})\mid v_i].
  \end{aligned}
\]
Dividing by two proves the claim.
\end{proof}

\section{Existence and Construction of RSGs}

In this section, we show that with a suitable choice of RSGs, the algorithm achieves a  conditional buyer-by-buyer value retention guarantee arbitrarily close to $1/4$. To establish this,
we first prove the existence of score generators with capped integer values that satisfy a desirable distributional equation. We then show that the probability that the scores reach a value $h$ decays exponentially with $h$.

We first exhibit how to argue the value retention in \Cref{sec: value-retention} using the distributional equation and exponential tail guarantees.
We then give an existential proof of the distributional equation guarantee in \Cref{sec:RSG-existence}, and also give an efficient construction of such score generators in \Cref{sec:effective-RSG-proof}; we isolate the existential proof due to its simplicity. We defer the proof of the exponential tails of the scores to \Cref{sec:Vanishing-Cap-Error}.

To conveniently state our guarantees, we introduce some useful notation. For a vector $y \in \mathbb{R}^m$ and a subset $A \subseteq [m]$, define the \emph{restriction} $y|_A$ to be
\[
    (y|_A)_j = \begin{cases}
        y_j, & \text{ if } j \in A \\
        0, & \text{otherwise}
    \end{cases}.
\] Also, we use $\overset{d}{=}$ to denote equality in distribution, and $\mathbf 1 \in \mathbb{R}^m$ to denote the all-ones vector.
We first formally state the distributional guarantee.

\begin{lemma}
\label{lem:capped-fixed-point}
Fix an integer $N\ge1$ and an optimal solution $\overline{x}$
to~\eqref{lp:subadditive} with $0<\theta<1$. Let
$\mu_{i,\tau}$ and $\mu_i$ be the induced conditional and
unconditional tentative-bundle distributions defined
in~\eqref{eq:mu-conditional} and~\eqref{eq: mu_def}.
There exists a collection of score generators
$(\RSG_{N,i}^\ast)_{i\in[n]}$ supported on
$\mathcal B_N=\{0,\ldots,N\}^m$ satisfying the following:
\begin{itemize}
    \item \textbf{Distributional guarantee.}
    For every buyer $i\in[n]$ and type $\tau\in\Gamma_i$,
    let $b_i\sim\RSG_{N,i}^\ast(v_{i,\tau})$ and independently
    sample $X_i\sim\mu_{i,\tau}$.
    Independently of these draws, generate two reference
    profiles $Y^0,Y^1$ by independently sampling
    $v_k^r\sim\mathcal D_k$ and
    $Y_k^r\sim\RSG_{N,k}^\ast(v_k^r)$ for each $k\in[n]$
    and $r\in\{0,1\}$, using fresh randomness for every
    scoring call. Let $\Theta_i(Y^0,Y^1)$ be the effective
    threshold as defined in~\eqref{eq:effective-threshold}. Then
    \begin{align}
    \label{eq:dist-eq}
        b_i
      \overset{d}{=}
      \bigl(\min\{N\mathbf1,\mathbf1+
        \Theta_i(Y^0,Y^1)\}\bigr)|_{X_i},
    \end{align}
    where the minimum
    is taken coordinatewise.

    \item \textbf{Running-time guarantee.}
    Each scoring call can be implemented
    in expected time polynomial in $n, m$ and $2^N$.
\end{itemize}
\end{lemma}

Given score generators $(\RSG_i)_{i\in[n]}$, define
$q_{ij}(h)=\Pr[b_{i,j}\ge h]$, where
$v_i\sim\mathcal D_i$ and $b_i\sim\RSG_i(v_i)$, and let
$Q_j(h)=\sum_{i\in[n]}q_{ij}(h)$. For the score generators satisfying the distributional equation of \Cref{lem:capped-fixed-point}, we can prove that $Q_j(N)$ decays exponentially. We defer the proof of this lemma to Section~\ref{sec:Vanishing-Cap-Error}.

\begin{restatable}[Exponential tail for RSGs]{lemma}{exptailbound}
\label{lem:exp-tail-bound}
Let $(\RSG_i)_{i\in[n]}$ be any collection of score generators
supported on $\mathcal B_N$ satisfying the distributional equation~\eqref{eq:dist-eq} in~\Cref{lem:capped-fixed-point} with respect to these
tentative-bundle distributions $(\mu_{i,\tau})_{i\in [n],\tau \in \typeset_i}$ corresponding to
a feasible solution to \ref{lp:subadditive} with $0 < \theta < 1$ and independent reference
profiles generated by the same RSGs. Then, there exists a universal
constant $c>0$ such that, for every item $j\in[m]$,
\[
  Q_j(N)
  \le \frac{\theta}{1-\theta}(1+c)^{-(N-1)}.
\]
\end{restatable}

With these two lemmas, we can show the following conditional buyer-by-buyer value retention guarantee.

\begin{lemma}[Buyer-wise Value Retention]
\label{lem:ALG-LB-caperror}
Fix $0<\theta<1$ and an optimal solution to
\eqref{lp:subadditive}, with induced tentative-bundle
distributions $\mu_{i,\tau}$ and $\mu_i$.
For every $0<\epsilon<1/2$, there is a choice of cap $N$
such that the score generators from
\Cref{lem:capped-fixed-point} satisfy, for every buyer $i$
and type $\tau\in\Gamma_i$,
\[
  \E[v_i(W_i^{(1)})\mid v_i=v_{i,\tau}]
  \ge
  \left(\frac12-\epsilon\right)
  \E_{X_i\sim\mu_{i,\tau}}[v_{i,\tau}(X_i)].
\]
Each scoring call runs in expected time polynomial in
$n,m,1/\epsilon$, and $(1-\theta)^{-1}$.
\end{lemma}

With this lemma, we first show how to complete the proof of \Cref{thm:main-result}.

\begin{proof}[Proof of \Cref{thm:main-result}]
Fix $0<\epsilon<1/4$, and set $\theta=1-2\epsilon$.
Let $\overline{x}$ be an optimal solution to
\ref{lp:subadditive}, and use its induced conditional
tentative-bundle distributions $(\mu_{i, \type})_{i \in [n], \type \in \typeset_i}$ defined in~\eqref{eq:mu-conditional}.

Apply \Cref{lem:ALG-LB-caperror} with accuracy parameter
$\epsilon$. For every buyer $i$ and type $\tau$, this gives
\[
  \E[v_i(W_i^{(1)})\mid v_i=v_{i,\tau}]
  \ge
  \left(\frac12-\epsilon\right)
  \E_{X_i\sim\mu_{i,\tau}}[v_{i,\tau}(X_i)].
\]
Applying \Cref{lem:sharpened-mirror} yields
\[
  \begin{aligned}
    \E[v_i(\ALG_i)\mid v_i=v_{i,\tau}]
    &\ge
      \frac12
      \E[v_i(W_i^{(1)})\mid v_i=v_{i,\tau}]\\
    &\ge
      \left(\frac14-\frac{\epsilon}{2}\right)
      \E_{X_i\sim\mu_{i,\tau}}[v_{i,\tau}(X_i)].
  \end{aligned}
\]

Summing over
buyers, and using~\eqref{eq:tentative-bundle-value}, we obtain
\[
  \begin{aligned}
    \E\!\left[\sum_{i\in[n]}v_i(\ALG_i)\right]
    &\ge
      \left(\frac14-\frac{\epsilon}{2}\right)
      \sum_{i\in[n]}\E[v_i(X_i)]=
      \left(\frac14-\frac{\epsilon}{2}\right)
      \mathrm{LP(\theta)}^*\\
    &\ge
      \left(\frac14-\frac{\epsilon}{2}\right)
      (1-2\epsilon)\,\mathrm{LP(1)}^*\ge
      \left(\frac14-\epsilon\right)\,\mathrm{LP(1)}^*.
  \end{aligned}
\]
The second inequality follows by scaling an optimal solution to
$\mathrm{LP(1)}$ by $\theta$, which gives a feasible solution
to $\mathrm{LP(\theta)}$. Also, note here that $\mathrm{LP(1)}^*$
is the ex-ante benchmark, and thus the value retention argument is complete.

We now argue the running time. Since $(1-\theta)^{-1}=(2\epsilon)^{-1}$,
\Cref{lem:ALG-LB-caperror} gives an expected running time
polynomial in $n,m$, and $1/\epsilon$ given sampling access to
the conditional tentative bundle distributions. By \Cref{fact: LP-OPT}, these
bundle distributions can be sampled with expected polynomial bit complexity. Including
preprocessing, the algorithm therefore runs in expected time
polynomial in $n, m$ and $1/\epsilon$.
\end{proof}

\subsection{Value Retention Guarantee}
\label{sec: value-retention}

We now show the proof of \Cref{lem:ALG-LB-caperror} using \Cref{lem:capped-fixed-point} and \Cref{lem:exp-tail-bound}.

\begin{proof}[Proof of \Cref{lem:ALG-LB-caperror}]
Fix $0<\epsilon<1/2$ and a cap $N$, to be chosen below,
and use the score generators from
\Cref{lem:capped-fixed-point}.
Fix a buyer $i$ and a type $\tau$, and condition on
$v_i=v_{i,\tau}$.
Unless otherwise indicated, all probabilities and expectations
below are under this conditioning.

Let $b'$ be the reference score profile used by the online
algorithm, and independently generate another reference
profile $b''$. Set $\Theta_i=\Theta_i(b',b'')$
as in~\eqref{eq:effective-threshold}.
The vector $\Theta_i$ is independent of buyer $i$'s score $b_i$.

For the analysis, independently sample an auxiliary bundle
$X\sim\mu_{i,\tau}$ and an independent copy
$\widetilde\Theta_i$ of $\Theta_i$, and define
\[
  \widehat b_i
  =
  \bigl(\min\{N\mathbf1,\mathbf1+\widetilde\Theta_i\}\bigr)|_X.
\]
By \eqref{eq:dist-eq}, $\widehat b_i$ and $b_i$ have the same
distribution under the fixed valuation. Since each is
independent of $\Theta_i$, we also have  $(b_i,\Theta_i)\overset{d}{=}(\widehat b_i,\Theta_i)$.
Thus, we have
\[
    \E[v_i(W_i^{(1)}) \mid v_i=v_{i, \type}] = \E[v_{i, \type}\{j:\widehat b_{i,j}>\Theta_{i,j}\}].
\]

Define
\[
  S=\{j\in X:
       \widetilde\Theta_{i,j}\ge\Theta_{i,j},\
       \Theta_{i,j}<N\},
  \qquad
  \widetilde S=\{j\in X:
       \Theta_{i,j}\ge\widetilde\Theta_{i,j},\
       \widetilde\Theta_{i,j}<N\}.
\]
Since the thresholds are integral, we have $S=\{j:\widehat b_{i,j}>\Theta_{i,j}\}$. Consequently,
\[
  \E[v_i(W_i^{(1)})\mid v_i=v_{i,\tau}]
  =\E[v_{i, \type}(S)].
\]
The two threshold vectors are independent and identically
distributed, and are independent of $X$. Hence $S$ and
$\widetilde S$ are identically distributed.
Define the cap-tie set over all items by
\[
  C_{i,N}
  =
  \{j\in[m]:
      \Theta_{i,j}=\widetilde\Theta_{i,j}=N\}.
\]
Then $S\cup\widetilde S=X\setminus C_{i,N}$.
Moreover, $C_{i,N}$ is independent of $X$.
By subadditivity and nonnegativity,
\[
  \begin{aligned}
    2\E[v_{i, \type}(S)]
    &=\E[v_{i, \type}(S)+v_{i, \type}(\widetilde S)]\ge\E[v_{i, \type}(X\setminus C_{i,N})]\\
    &\ge
      \E\!\left[
        \mathbf{1}_{\{C_{i,N}=\varnothing\}}v_{i, \type}(X)
      \right]=\Pr[C_{i,N}=\varnothing]\,\E[v_{i, \type}(X)].
  \end{aligned}
\]
It remains to bound the cap-tie probability.
Independence of the two threshold vectors gives
\[
  \Pr[\Theta_{i,j}=\widetilde\Theta_{i,j}=N]
  =\Pr[\Theta_{i,j}=N]^2.
\]
Since the effective threshold is at most the larger of the
two reference-profile maxima, a union bound yields
\[
  \Pr[\Theta_{i,j}=N]\le 2Q_j(N).
\]
Therefore, another union bound and
\Cref{lem:exp-tail-bound} give
\[
  \begin{aligned}
    \Pr[C_{i,N}\ne\varnothing]
    &\le
      \sum_{j\in[m]}\Pr[\Theta_{i,j}=N]^2\le 4\sum_{j\in[m]}Q_j(N)^2\\
    &\le
      4m\left(\frac{\theta}{1-\theta}\right)^2
      (1+c)^{-2(N-1)}.
  \end{aligned}
\]
Choose
\[
  N
  =
  1+\left\lceil
    \frac{
      \log\!\left(
        \max\left\{
          1,\frac{2m\theta^2}
                  {\epsilon(1-\theta)^2}
        \right\}
      \right)
    }{2\log(1+c)}
  \right\rceil.
\]
Then $\Pr[C_{i,N}\ne\varnothing]\le2\epsilon$.
Substituting into the value bound above proves
\[
  \E[v_i(W_i^{(1)})\mid v_i=v_{i,\tau}]
  \ge
  \left(\frac12-\epsilon\right)
  \E_{A\sim\mu_{i,\tau}}[v_{i,\tau}(A)].
\]
Finally, since $c>0$ is universal,  $N=O\!\left(
    1+\log\frac{m}{\epsilon(1-\theta)^2}
  \right)$.
The running-time guarantee in
\Cref{lem:capped-fixed-point} therefore gives expected time
polynomial in $n,m,1/\epsilon$, and $(1-\theta)^{-1}$.
\end{proof}

\subsection{Vanishing Cap Error}\label{sec:Vanishing-Cap-Error}
This section is dedicated to proving \Cref{lem:exp-tail-bound}. For notational convenience, we often drop the comma in the subscripts. Throughout this section, we make use of the fact that $Q_j(h)$ is decreasing in $h$ and that, by the property of Equation~\eqref{eq:alpha-sub-critical}, the following inequality holds for the score generators from \Cref{lem:capped-fixed-point}:
\begin{equation}\label{eq:subcritical-Q}
    Q_j(1)=\sum_{i\in [n]}\Pr[b_{ij}\geq 1]=\sum_{i\in [n]}\Pr[j\in X_i]\leq \theta<1.
\end{equation}

Our main goal will be to prove the following lemma:
\begin{lemma}\label{lem:difficult-lemma}
    Let $(\RSG_i)_{i\in[n]}$ be any collection of score generators
supported on $\mathcal B_N$ satisfying the distributional equation~\eqref{eq:dist-eq} in~\Cref{lem:capped-fixed-point} w.r.t. the
tentative-bundle distributions $(\mu_{i,\tau})_{i\in [n],\tau \in \typeset_i}$ corresponding to
a solution to \ref{lp:subadditive} and independent reference
profiles generated by the same RSGs. There is a universal constant $c>0$ such that for all items $j\in [m]$ the following inequality holds for any $1\leq h<N$:
    $$Q_j(h)-Q_j(h+1)\geq cQ_j(h)(1-Q_j(h)).$$
\end{lemma}

Once \Cref{lem:difficult-lemma} is proven, \Cref{lem:exp-tail-bound} readily follows; we restate it for convenience.
\exptailbound*
\begin{proof}[Proof of \Cref{lem:exp-tail-bound} assuming \Cref{lem:difficult-lemma}]
    Rewriting the bound from \Cref{lem:difficult-lemma} gives
    $$Q_j(h+1)\leq Q_j(h)(1-c+cQ_j(h)).$$
    Alternatively, we see that
    $$1-Q_j(h+1)\geq 1-Q_j(h)(1-c+cQ_j(h))=(1-Q_j(h))(1+cQ_j(h)).$$
    Combining these inequalities and using the inequality from Equation~\eqref{eq:subcritical-Q} yields
    $$Q_{j}(h+1)\leq\frac{Q_j(h+1)}{1-Q_j(h+1)}\leq \frac{Q_j(h)(1-c+cQ_j(h))}{1-Q_j(h+1)}\leq \frac{Q_j(h)(1-c+cQ_j(h))}{(1-Q_j(h))(1+cQ_j(h))}\leq \frac{Q_j(h)}{1-Q_j(h)}\cdot \frac{1}{1+c}.$$
    The last inequality follows because for $z\in [0,1]$ the function
    $$\frac{1-c+cz}{1+cz}$$
    is increasing in $z$. Choosing $z=1$ then gives the desired bound.
    Using this recursion together with the fact that $Q_j(1)\leq \theta$ gives the desired bound.
\end{proof}
To prove \Cref{lem:difficult-lemma}, we first introduce some notation. Fix $j\in [m]$ and let
$$\alpha_{ij}(h)=\prod_{k<i}(1-q_{kj}(h)), \quad  \beta_{ij}(h)=\prod_{k\geq i}(1-q_{kj}(h)), \quad \rho_{ij}=\prod_{k<i}(1-\pi_{kj}),$$
where $\pi_{ij}=\Pr[j\in X_i]$. Here, $\alpha_{ij}(h)$ represents the probability that all buyers prior to buyer $i$ have a score smaller than $h$, i.e., $\Pr[H_{ij}<h]$, and $\beta_{ij}(h)$ represents the probability that buyer $i$ and all later buyers have a score smaller than $h$. Furthermore, for the score generators from \Cref{lem:capped-fixed-point},  $\Pr[j\in X_i]=\Pr[b_{ij}>0]$. Hence,
$$\Pr[H_{ij}=0]=\prod_{k<i}(1-\Pr[b_{kj}>0])=\prod_{k<i}(1-\Pr[j\in X_k])=\rho_{ij}.$$
Let $s_j(h)=\alpha_{ij}(h)\beta_{ij}(h)$ be the probability that all buyers have a score smaller than $h$ for item $j$ and $f_{ij}(h)=\alpha_{ij}(h)-s_j(h)$ be the probability that at least one buyer has a score of at least $h$ and all buyers prior to $i$ have a smaller score. We set $f_{(n+1)j}(h)=0$. We say that buyer $i$ \emph{overshoots $h$} if all buyers prior to $i$ have a score smaller than $h$ and buyer $i$ has a score that is strictly larger than $h$. The probability of this event occurring is exactly $\alpha_{ij}(h)q_{ij}(h+1)$. Observe that for all $i\in [n]$ the following holds:
\begin{equation}\label{eq:decay-f}f_{ij}(h)-f_{(i+1)j}(h)=\underbrace{\alpha_{ij}(h)(q_{ij}(h)-q_{ij}(h+1))}_{\text{not overshooting $h$}}+\underbrace{\alpha_{ij}(h)q_{ij}(h+1)}_{\text{overshooting $h$}}.\end{equation}
In other words, the decay of $f_{ij}(h)$ consists of overshooting and landing exactly at $h$. By definition of $f_{ij}(h)$, note that $f_{1j}(h)=1-s_j(h)$. So, summing Equation~\eqref{eq:decay-f} over all buyers gives
$$\begin{aligned}
    1-s_j(h)&=\sum_{i\in [n]}(f_{ij}(h)-f_{(i+1)j}(h))\\
    &=\sum_{i\in [n]}\alpha_{ij}(h)(q_{ij}(h)-q_{ij}(h+1))+\sum_{i\in [n]}\alpha_{ij}(h)q_{ij}(h+1)\\
    &\leq \sum_{i\in [n]}(q_{ij}(h)-q_{ij}(h+1))+\sum_{i\in [n]}\alpha_{ij}(h)q_{ij}(h+1)\\
    &=Q_j(h)-Q_j(h+1)+\sum_{i\in [n]}\alpha_{ij}(h)q_{ij}(h+1).
\end{aligned}$$
Thus, the sum of the no-overshooting terms in Equation~\eqref{eq:decay-f} is bounded above by $Q_j(h)-Q_j(h+1)$. So, by studying the decay of $f$ and upper bounding the overshooting term, we can lower bound $Q_j(h)-Q_j(h+1)$. In the following lemma we prove a separate upper bound on the overshooting term. For the proof, we refer to Appendix~\ref{sec:Vanishing-Cap-Error-missing-proofs}.

\begin{restatable}[Overshooting Bound]{lemma}{overshooting}
    \label{lem:bound-overshoot}
   Let $(\RSG_i)_{i\in[n]}$ be any collection of score generators
supported on $\mathcal B_N$ satisfying the distributional equation~\eqref{eq:dist-eq} in~\Cref{lem:capped-fixed-point} with respect to these
tentative-bundle distributions $(\mu_{i,\tau})_{i\in [n],\tau \in \typeset_i}$ corresponding to
a solution to \ref{lp:subadditive} and independent reference
profiles generated by the same RSGs. For each item $j$ and any buyer $i$, the following bound holds for $1\leq h <N$:
\begin{equation}\label{eq:bound-alpha-linear}\alpha_{ij}(h)q_{ij}(h+1)\leq \pi_{ij}\left((1+s_j(h)^2)(1-s_j(h))-(s_j(h)^2+s_j(h)\rho_{ij}^2)f_{ij}(h)\right).\end{equation}
\end{restatable}

Returning to Equation~\eqref{eq:decay-f}, observe that Lemma~\ref{lem:bound-overshoot} applies to the overshooting term. So, it remains to analyse $f_{ij}(h)-f_{(i+1)j}(h)$ after applying Lemma~\ref{lem:bound-overshoot}. In fact, the inequality from Equation~\eqref{eq:bound-alpha-linear} contains an $f_{ij}(h)$ term. Thus, the decay of $f_{ij}(h)$ can be related to $f_{ij}(h)$ itself. We next transform this into a differential inequality. Fix $1\leq h<N$ and set $s=s_j(h)$. For now, assume
that $\pi_{i,j} > 0$ for all buyers $i \in [n]$ (handling the general case in Appendix~\ref{sec:Vanishing-Cap-Error-missing-proofs}). Then, we set $t_{i}=\sum_{k<i}\pi_{k,j}$ for $i\in\{1,...,n+1\}$ with $t_1=0$ and $t_{n+1}=:T\leq \theta< 1$.

We apply \Cref{lem:bound-overshoot} to
Equation~\eqref{eq:decay-f} and use $\alpha_{ij}(h)\leq1$.
Then, dividing by $\pi_{ij}>0$ and writing $s=s_j(h)$, we obtain
\begin{equation}\label{eq:almost-differential}
    \frac{f_{ij}(h)-f_{(i+1)j}(h)}{\pi_{ij}}\leq \frac{1}{\pi_{ij}}\left(q_{ij}(h)-q_{ij}(h+1)\right)+(1+s^2)(1-s)-(s^2+s\rho_{ij}^2)f_{ij}(h).
\end{equation}
To define $f$ on $[0,1]$, we linearly interpolate the points
$(t_i,f_{ij}(h))_{i\in[n+1]}$ on $[0,T]$ and extend the resulting
function by $f(t)=0$ for $t\in[T,1]$
(recalling that $f_{(n+1),j}(h):=0$).

Next, we define functions $g_1, g_2$ and $k$ on $[0,1]$.
Set $g_2(t)=-(1+s^2)(1-s)$ for all $t\in[0,1]$.
For $t\in[0,T)$, let $i\in[n]$ be the unique index with
$t\in[t_i,t_{i+1})$, and set
\[
    g_1(t)=s^2+s\rho_{ij}^2,\qquad
    k(t)=\frac{q_{ij}(h)-q_{ij}(h+1)}{\pi_{ij}}.
\]
For $t\in[T,1]$, set $g_1(t)=s^2+s\rho_{(n+1)j}^2$
and $k(t)=0$.
Observe that $f(0)=1-s$, $f(1)=0$, and $k$ is non-negative with
\[
    \int_0^1k(t)dt=Q_j(h)-Q_j(h+1).
\]
On each interval $(t_i,t_{i+1})$,
the LHS of Equation~\eqref{eq:almost-differential} equals $-f'(t)$.
As detailed in Appendix~\ref{sec:Vanishing-Cap-Error-missing-proofs},
for almost every $t\in[0,1]$, $f$ satisfies the differential inequality
\begin{equation} \label{eqn:true_dineq}
f'(t)\geq g_1(t)f(t)+g_2(t)-k(t),
\end{equation}
where $k(t)$ corresponds to the no-overshooting term, and $g_1$ and $g_2$ represent the decay of $f$ due to the overshooting terms. Now, let $y:[0,1]\to\mathbb R$ be the absolutely continuous solution of the differential equation
\begin{equation}\label{eqn:ideal_de}
y'(t)=g_1(t)y(t)+g_2(t)
\qquad\text{for almost every }t\in[0,1],
\end{equation}
with initial condition $y(0)=1-s$. Apart from the inequality versus equality, notice that the only other difference between \eqref{eqn:true_dineq} and \eqref{eqn:ideal_de} is that the former imposes an extra decay term; namely $-k(t)$, which is the contribution from the no-overshooting term. Since $f_{1j}(h)=1-s$, both $y$ and $f$ start from the same initial condition. However, since $f_{(n+1)j}(h) = f(T)=0$, $f$ is identically zero on $[T,1]$. In other words, if we can show that $y(1)>0$, then, intuitively, the contribution of the no-overshooting term cannot have been negligible. It is precisely this non-negligibility of the no-overshooting term that we then use to lower bound $Q_j(h)-Q_j(h+1)$. The following lemma quantifies this implication:

\begin{restatable}{lemma}{conversioncalculus}\label{lem:conversion-to-analysis}
Let $j \in [m]$ and $1 \le h < N$ be arbitrary, and set $s = s_j(h)$. For the functions defined above,
\begin{equation}\label{calc-bound}
    \exp\left(-\int_0^1g_1(x)dx\right)y(1)
    \leq \int_0^1\exp\left(-\int_0^tg_1(x)dx\right)k(t)dt
    \leq Q_j(h)-Q_j(h+1).
\end{equation}
\end{restatable}

The last ingredient now is an appropriate lower bound on the final value of $y$, with the integrating factor appearing in Equation~\eqref{calc-bound}. The proofs of this bound and of Lemma~\ref{lem:conversion-to-analysis} are deferred to Appendix~\ref{sec:Vanishing-Cap-Error-missing-proofs}.

\begin{restatable}{lemma}{randomcalculus}\label{lem:random-calculus-fact}
There exists a universal constant $c>0$ such that, for the functions $g_1$ and $y$ defined above and $s=s_j(h)\in(0,1]$,
\[
    \exp\left(-\int_0^1g_1(x)dx\right)y(1)\geq 2cs(1-s).
\]
\end{restatable}

We now have all the tools to prove \Cref{lem:difficult-lemma}.

\begin{proof}[Proof of Lemma~\ref{lem:difficult-lemma}]
    Fix $j\in[m]$ and $1\le h<N$, and set $s=s_j(h)$.    
    Combining Lemmas~\ref{lem:conversion-to-analysis} and~\ref{lem:random-calculus-fact}, we immediately obtain
    \begin{equation}\label{eq:diff-Q-bound}
        Q_j(h)-Q_j(h+1)\geq \exp\left(-\int_0^1g_1(x)dx\right)y(1)\geq 2c(1-s)s.
    \end{equation}
    Since $1-s$ is the probability that some buyer has a score greater than or equal to $h$, the union bound gives $1-s\leq Q_j(h)$. In other words, $s\geq 1-Q_j(h)$. Lastly, as
    $$s^{-1}=\prod_{i\in [n]}\frac{1}{1-q_{ij}(h)}\geq  \prod_{i\in [n]}(1+q_{ij}(h))\geq1+ Q_j(h),$$
    we also see that $1-s\geq \frac{Q_j(h)}{1+Q_j(h)}\geq \frac12 Q_j(h)$, where the last bound follows because $Q_j(h)\leq Q_j(1)\leq \theta<1$ by the inequality from Equation~\eqref{eq:subcritical-Q}. Combining these inequalities with the inequality from Equation~\eqref{eq:diff-Q-bound} establishes
    $$Q_j(h)-Q_j(h+1)\geq cQ_j(h)(1-Q_j(h)),$$
    as desired.
\end{proof}

\subsection{Existence of RSGs via Brouwer's Theorem}
\label{sec:RSG-existence}

Here, we give a short proof of existence of the desired RSGs using Brouwer's fixed-point theorem. By the previous discussion, this immediately implies the existence of an online algorithm that achieves a competitive ratio approaching $1/4$ from below.

\begin{proof}
Let
$K_N:=\prod_{i\in[n]}\prod_{\tau\in\Gamma_i}
\Delta(\mathcal B_N)$.
An element of $K_N$ specifies a score distribution for each buyer
and each possible type. Since all type sets are finite, $K_N$
is a nonempty finite product of finite-dimensional probability
simplices, and hence is compact and convex.

Define $F:K_N\to K_N$ as follows. Given $\RSG\in K_N$, the generator
$F(\RSG)_i$ on input $v_{i,\tau}$ samples $X_i\sim\mu_{i,\tau}$
according to~\eqref{eq:mu-conditional}. Independently, it generates
two reference profiles $Y^0,Y^1$ using $\RSG$ and returns
\[
  \bigl(\min\{N\mathbf1,\mathbf1+\Theta_i(Y^0,Y^1)\}\bigr)|_{X_i}.
\]
Thus, $F(\RSG)_i(v_{i,\tau})$ is the distribution of this vector,
including the randomness in $X_i$. Its scores lie in
$\mathcal B_N$, so $F$ maps $K_N$ into itself.

To verify continuity of $F$, represent $\RSG$ by its probabilities
$z_{k,\type,b}:=
\Pr_{b_k\sim\RSG_k(v_{k,\type})}[b_k=b]$.
The unconditional probability of score vector $b$ in row $k$
of a reference profile is
\[
  a_{k,b}(z)
  :=\sum_{\type\in\Gamma_k}q_{k,\type}z_{k,\type,b},
\]
which is linear in $z$. Independence implies that the probability
of any fixed pair of reference profiles $y^0,y^1$ is
\[
  \prod_{k\in[n]}a_{k,y_k^0}(z)a_{k,y_k^1}(z).
\]
For a fixed tentative bundle and a fixed pair of reference
profiles, the output of $F$ is deterministic. Consequently,
each output probability of $F(\RSG)_i(v_{i,\tau})$ is a finite
sum of these products, weighted by the fixed probabilities
$\mu_{i,\tau}(A)$. Each coordinate of $F$ is therefore a
polynomial in $z$, and $F$ is continuous.

Brouwer's fixed-point theorem now gives
$\RSG_N^\ast\in K_N$ satisfying $F(\RSG_N^\ast)=\RSG_N^\ast$.
For each buyer $i$ and type $\tau$, this equality says that
$\RSG_{N,i}^\ast(v_{i,\tau})$ is the distribution obtained by
sampling $X_i\sim\mu_{i,\tau}$ and returning the capped successor
of the effective threshold generated by two independent
reference profiles from $\RSG_N^\ast$, restricted to $X_i$.
This is the stated distributional guarantee.
\end{proof}

\subsection{Construction of the RSGs}
\label{sec:effective-RSG-proof}

We now implement the RSGs by an explicit recursive algorithm.
To define the RSG, we use the subroutine $\operatorname{CapHeight}(\cdot, \cdot, \cdot)$,
which will be defined below. Throughout this construction, the distributions $\mu_{i,\tau}$
and $\mu_i$ are induced by the chosen optimal LP solution.

\textbf{RSG Construction.} On input $v_i=v_{i,\tau}$, the RSG for buyer $i$, $\RSG_i$,  first samples
$X_i\sim\mu_{i,\tau}$ according to~\eqref{eq:mu-conditional}
and then returns $\operatorname{CapHeight}(i,N,X_i)$, defined
below. Thus, conditional on $(v_i,X_i)=(v_{i,\tau},A)$, its
score distribution is exactly the output distribution of
$\operatorname{CapHeight}(i,N,A)$.

The distributions $(\mu_k)_{k\in[n]}$ used inside the recursion
are the unconditional bundle distributions
from~\eqref{eq: mu_def}. Indeed, averaging the conditional
sampling rule over $v_k\sim\mathcal D_k$ gives $X_k\sim\mu_k$.
Consequently, an unconditional reference score for buyer $k$
can be generated by sampling $L_k\sim\mu_k$ and returning
$\operatorname{CapHeight}(k,N,L_k)$, without explicitly sampling
a valuation.

\begin{algorithmbox}{$\operatorname{CapHeight}(i,h,A)$}
\label{alg:cp-height}
\textbf{Input:} A buyer $i\in[n]$, an integer depth $h\ge0$, and a set
$A\subseteq[m]$.

\textbf{Output:} A (random) score vector in $\{0,\ldots,h\}^m$, equal to zero
outside $A$.
\begin{enumerate}
  \item If $h=0$ or $A=\varnothing$, return the zero vector.
  \item For each $r\in\{0,1\}$ and $k\in[n]$, independently draw
  $L_k^r\sim\mu_k$ and generate
  \[
    Y_k^r=\operatorname{CapHeight}(k,h-1,A\cap L_k^r).
  \]
  \item Compute the effective threshold $\Theta_i(Y^0, Y^1)$.
  \item Return the vector $b$ given by
  \[
    b_j=
    \begin{cases}
      1+\Theta_{i,j}(Y^0, Y^1),&j\in A,\\
      0,&j\notin A.
    \end{cases}
  \]
\end{enumerate}
\end{algorithmbox}

The depth decreases at each recursive call, so the algorithm always
terminates. At depth $h\ge1$, every child score is at most $h-1$.
Consequently, the returned scores are at most $h$ and are zero
outside $A$. We note that the algorithm produces scores that are correlated across item coordinates, as the same sampled bundles are used across items.

For convenience, we formally restate \Cref{lem:capped-fixed-point} for the $\operatorname{CapHeight}$ construction.

\begin{lemma}[Distributional guarantee of $\operatorname{CapHeight}$]
\label{lem:cp-distributional-equation}
Fix an integer $N\ge1$, and let $(\mu_i)_{i\in[n]}$ be the
unconditional tentative-bundle distributions induced by an
optimal solution to $\mathrm{LP}(\theta)$ with $0<\theta<1$.
The procedure $\operatorname{CapHeight}$ satisfies the following:
\begin{itemize}
    \item Each call $\operatorname{CapHeight}(\cdot,N,\cdot)$ runs in expected time $\operatorname{poly}\bigl(n,m,2^N\bigr)$.
    \item For any $i \in [n]$ and $A \subseteq [m]$, let $b_i = \operatorname{CapHeight}(i,N,A)$.
    For each $r\in\{0,1\}$ and
    $k\in[n]$, independently draw $L_k^r\sim\mu_k$ and set $Y_k^r=\operatorname{CapHeight}(k,N,L_k^r)$
    using fresh randomness for each call.
    Let $\Theta_i(Y^0,Y^1)$ be
    the effective threshold computed from the profiles $Y^r = (Y_k^r)_{k \in [n]}$, $r \in \{0, 1\}$. Then,
    \[
      b_i
      \overset{d}{=}
      \bigl(\min\{N\mathbf 1,\mathbf 1+\Theta_i(Y^0,Y^1)\}\bigr)|_A,
    \]
    where $\mathbf 1 \in \mathbb{Z}^m$ is the all $1$'s vector.
\end{itemize}
\end{lemma}

\emph{Remark.}
For the $\operatorname{CapHeight}$ construction, the distributional
identity holds for every fixed tentative bundle $A\subseteq[m]$.
Averaging over $A\sim\mu_{i,\tau}$ gives the distributional guarantee in
\Cref{lem:capped-fixed-point}. The stronger identity also allows us
to condition on $X_i=A$ throughout the proof of
\Cref{lem:ALG-LB-caperror}. Thus, with the same choice of cap, for every buyer $i$,
type $\tau\in\Gamma_i$, and bundle $A$ with $\mu_{i,\tau}(A)>0$,
\[
  \E[v_i(W_i^{(1)})\mid v_i=v_{i,\tau},\,X_i=A]
  \ge \left(\frac12-\epsilon\right)v_{i,\tau}(A).
\]

To prove \Cref{lem:cp-distributional-equation}, we show the following two strong consistency properties achieved by the procedure: (i) restricting the output to a subset of coordinates preserves the score distribution on the requested coordinates and (ii) capping the output at a lower height gives exactly
the distribution obtained by running the procedure at that height.

Write $b_i^{(h)}(A)=(b_{i,j}^{(h)}(A))_{j\in[m]}$ for the random
output on input $(i,h,A)$ to the $\operatorname{CapHeight}$ procedure.
Also, for each $h\ge0$, define $D_h$ to be the distribution of a full score
profile sampled as follows: independently for each $k\in[n]$, draw
$L_k\sim\mu_k$ and then generate
$b_k=\operatorname{CapHeight}(k,h,L_k)$. In particular, $D_N$ is the
unconditional reference-profile distribution of the RSGs just defined.
First, we state the restriction guarantee.

\begin{claim}[Restriction consistency]
\label[claim]{clm:cp-restriction}
For every $h\ge0$ and $B\subseteq A\subseteq[m]$,
\[
  b_i^{(h)}(B)\overset{d}{=}b_i^{(h)}(A)|_B.
\]
\end{claim}

Write $z\wedge h$ for capping every entry of a score vector or
profile $z$ at height $h$. With this, we formally state the capping consistency guarantee.

\begin{claim}[Capping consistency]
\label[claim]{clm:cp-capping}
For every $\ell\ge h\ge0$ and $A\subseteq[m]$,
\begin{equation}\label{eq:cp-capping}
  b_i^{(\ell)}(A)\wedge h\overset{d}{=}b_i^{(h)}(A).
\end{equation}
\end{claim}

With these claims, we first complete the proof of \Cref{lem:cp-distributional-equation}.

\begin{proof}[Proof of \Cref{lem:cp-distributional-equation}]
We first show that for any $h \ge 1$ and independent profiles $Y^0,Y^1$
with distribution $D_{h-1}$, we have
\begin{equation}\label{eq:cp-recursion}
  b_i^{(h)}(A)\overset{d}{=}
  \bigl(\mathbf1+\Theta_i(Y^0,Y^1)\bigr)|_A.
\end{equation}

Fix $h\ge1$. Conditional on a child bundle
$L_k^r$, \Cref{clm:cp-restriction} shows that the output of the child call
on $A\cap L_k^r$ has the same distribution as
$b_k^{(h-1)}(L_k^r)$ restricted to $A$. Averaging over the independent
bundle draws, and using independence of the child calls, shows that
their two profiles on $A$ have the distribution of two independent
full profiles from $D_{h-1}$ restricted to $A$.
The threshold on each item of $A$ is unchanged by this restriction.
The algorithm then adds one on $A$ and assigns zero outside $A$,
which proves \eqref{eq:cp-recursion}.

Now, applying \Cref{clm:cp-capping} with $\ell=N+1$ and $h=N$, and then
applying \eqref{eq:cp-recursion} at depth $N+1$, we obtain
\begin{equation}\label{eq:cp-consistency}
    b_i \overset{d}{=} b_i^{(N)}(A)
  \overset{d}{=}b_i^{(N+1)}(A)\wedge N
  \overset{d}{=} \bigl(\mathbf1+\Theta_i(Y^0,Y^1)\bigr)|_A \wedge N
  \overset{d}{=}
  \bigl(\min\{N\mathbf1,\mathbf1+\Theta_i(Y^0,Y^1)\}\bigr)|_A.
\end{equation}
Here $Y^0$ and $Y^1$ are independent reference profiles generated
by $D_N$, which correspond exactly to the full profiles generated by the $\operatorname{CapHeight}$ RSGs themselves. This proves the distributional guarantee.

We now prove the running time guarantee. The algorithm already restricts each recursive call to the coordinates
needed by its parent. At a nonempty call of positive depth
requesting $A$, the expected total number of coordinates requested
by its children is
\[
  \sum_k\E[|A\cap L_k^0|\mid A]+\sum_k\E[|A\cap L_k^1|\mid A]
  =2\sum_{j\in A}\sum_k\Pr_{L_k\sim\mu_k}[j\in L_k]
  \le2\theta|A|.
\]
Here we use the $\theta$-subcriticality
in~\eqref{eq:alpha-sub-critical}. Thus a root on $A$ generates
at most $|A|(2\theta)^d$ requested coordinates in expectation
at level $d$, and at most $|A|2^{N+1}$ over all levels through $N$.
Each nonempty call contains at least
one requested coordinate. Empty calls, the $2n$ bundle samples, and
the local threshold computation can be charged to the parent at
polynomial cost in $n$, $m$, and $\log(N+1)$.

Consequently, a depth-$N$ call, and also all $2n$ reference and actual
calls together, have expected cost
$2^N\operatorname{poly}(n,m,\log(N+1))$, given access to sampling oracles for the tentative bundles $(\mu_i)_{i \in [n]}$.
Since the chosen optimal LP solution has polynomial support and polynomial
encoding length (\Cref{fact: LP-OPT}), both the conditional distributions $\mu_{i,\tau}$
and the unconditional distributions $\mu_i$ can be sampled in
expected polynomial time.
\end{proof}

\paragraph{Proof of Consistency Lemmas.}
We first prove the restriction consistency.

\begin{proof}[Proof of \Cref{clm:cp-restriction}]
We proceed by induction on $h$. It is immediate at
depth zero or when $B=\varnothing$. Otherwise, couple the two calls
using the same bundles $L_k^r$. Their corresponding child calls
request $A\cap L_k^r$ and $B\cap L_k^r$. By induction, their outputs
can be coupled to agree on $B\cap L_k^r$; both are zero on
$B\setminus L_k^r$. The two parent calls therefore see identical
scores on $B$. All maxima and eligibility tests act coordinatewise,
so the returned vectors also agree on $B$.
\end{proof}

Next, we show the capping consistency.

\begin{proof}[Proof of \Cref{clm:cp-capping}]
    We first verify that the effective threshold commutes with capping:
for any two profiles $Y^0,Y^1$ and $a\ge0$,
\begin{equation}\label{eq:cp-threshold-capping}
  \Theta_i(Y^0\wedge a,Y^1\wedge a)
  =\Theta_i(Y^0,Y^1)\wedge a.
\end{equation}
Indeed, capping the profiles caps each full maximum and each prefix
maximum at $a$. A candidate below $a$ retains both its value and its
eligibility: comparing it with a prefix maximum gives the same result
before and after capping that maximum. Every candidate at least $a$
becomes $a$ and is eligible, since all capped prefix maxima are at
most $a$. Taking the smallest eligible candidate therefore caps the
original effective threshold at $a$, proving
\eqref{eq:cp-threshold-capping}.

We now induct on $h$, with the case $h=0$ immediate. Fix $\ell\ge h\ge1$
and let $Y^0,Y^1$ be independent profiles with distribution
$D_{\ell-1}$. By the induction hypothesis, applied to each row
conditional on its tentative bundle, $Y^0\wedge(h-1)$ and
$Y^1\wedge(h-1)$ are independent profiles with distribution $D_{h-1}$.
Using \eqref{eq:cp-recursion}, \eqref{eq:cp-threshold-capping}, and
$(\mathbf1+z)\wedge h=\mathbf1+(z\wedge(h-1))$, we obtain
\[
  \begin{aligned}
    b_i^{(\ell)}(A)\wedge h
    &\overset{d}{=}
      \bigl((\mathbf1+\Theta_i(Y^0,Y^1))\wedge h\bigr)|_A\\
    &= \bigl(\mathbf1+
        \Theta_i(Y^0\wedge(h-1),Y^1\wedge(h-1))\bigr)|_A\\
    &\overset{d}{=}b_i^{(h)}(A).
  \end{aligned}
\]
This completes the induction.
\end{proof}

\section{Proof of the Impossibility Result}
\label{sec:exante-two-step}

In this section, we prove \Cref{thm:negative-intro}. We first state a more detailed version
of \Cref{thm:negative-intro} which formalises the specific negative result claimed.
As our input uses a hypergraph to describe the items in its online allocation problem input, where
the arriving buyers are assigned subsets of (hyper)edges, we first review some standard hypergraph terminology. Afterwards, we relate this back to the online input, where we state
the key technical properties of the final buyer's valuation function in \Cref{lem:final_valuation}. In \Cref{subsec:exante-two-step-input} we complete the proof of the negative result assuming \Cref{lem:final_valuation}, and in \Cref{subsec:exante-two-step-g} we prove this lemma. In \Cref{sec:prophet-extension}, we use a different hypergraph to prove the same bound against the prophet benchmark.
\begin{theorem}
\label{thm:exante-two-step}
Let
\[
  \rho=\frac{e^3-2e+1}{2e^3-3e+2}
       \approx 0.46004.
\]
For every $\eta>0$, there is a subadditive valuation input with ex-ante value $\mathrm{LP}(1)^*$, such that
every online algorithm has expected social welfare at most
$
  (\rho+\eta)\, \mathrm{LP}(1)^*.
$
All of the buyers except the final buyer have i.i.d. additive valuations.
\end{theorem}

\paragraph{Hypergraph notation and parameters.}
A hypergraph $H=(U,M)$ is specified by vertices $U$ and (hyper)edges $M$, where
each edge $e \in M$ is a subset of $U$.
We adopt the standard notation that $E(H)$ denotes the edges of a hypergraph $H$ (i.e., $E(H) = M$).
An edge $e$ is \emph{incident to} a vertex $r \in U$ if $r\in e$, and we define
$
  \delta_H(r)=\{e\in M:r\in e\}
$
to be the set of edges incident to $r$. An edge \emph{meets} a vertex set
$J \subseteq U$ if $e\cap J\ne\varnothing$, and \emph{avoids} $J$ if
$e\cap J=\varnothing$. Meeting $J$ requires at least one vertex in $J$,
not all vertices of $e$ to lie in $J$. For $W\subseteq U$, the \emph{induced subhypergraph} $H[W]$ has vertex
set $W$ and edge set
\[
  E(H[W])=\{e\in E(H):e\subseteq W\}.
\]
For $J\subseteq U$, write $H-J:=H[U\setminus J]$ for \emph{induced
vertex deletion}: remove the vertices of $J$ and every edge meeting
$J$, without shortening any edge.

Our exact hypergraph $H = (U,M)$ is parameterised by an integer $k\ge2$. Specifically, $H$ is a \emph{complete $k$-uniform hypergraph}
on $k^2$ vertices (i.e., $|U| = k^2$), where each subset of $U$ of size $k$ is an edge of $H$.
For a finite vertex set $W$, write
$\binom{W}{t}$ for the family of its $t$-element subsets. Then,
\[
 M=\binom Uk,\qquad m=|M|=\binom{k^2}{k}.
\]
To prove \Cref{thm:exante-two-step}, we will need to take $k$ arbitrarily large, and so
we adopt the standard Bachmann–Landau notation; i.e., $o(1)$ is a function tending to zero
as $k \rightarrow \infty$.
\paragraph{Defining the online allocation input.}
We next describe our online allocation input, assuming we have already constructed $H$ for a fixed value of $k$.
Our input has $k+1$ buyers, and the items of the input are the edges of $H =(U,M)$; that is, we have $m = |M|$,
and each buyer $i \in [k+1]$ is allocated a bundle/subset $S_i \subseteq M$ of edges of $H$.

We next specify the first $k$ arriving buyers, which we call the \textit{early buyers}. They are identically distributed, and their types are induced by the vertices of $H$.
Specifically, for each buyer $i \in [k]$, let $\typeset_i=\{0\}\cup U$, with
\[
\renewcommand{\arraystretch}{1.25}
\begin{array}{c@{\qquad}c@{\qquad}c}
  \text{type}&\text{valuation on }S\subseteq M&\text{probability}\\\hline
  0&v_{i,0}(S)=0&\typeprob_{i,0}=1/k\\
  r\in U&v_{i,r}(S)=|S\cap\delta_H(r)|&
             \typeprob_{i,r}=(1-1/k)/k^2.
\end{array}
\]
In other words, assuming buyer $i \in [k]$ has type $r \in U$, they are only interested in the edges of $H$
which are incident to $r$, i.e., the \textit{star} $\delta_{H}(r)$, and each such edge is worth $1$ to them. Notice that the valuation
of each buyer $i \in [k]$ is additive over $M$. Finally, we note that the $|U| = k^2$ nonzero types are distinct.
\paragraph{Specifying the final buyer.}
The distributions of the first $k$ buyers are now fixed. It remains to
choose the nonzero valuation of buyer $k+1$. For a normalised, monotone,
subadditive valuation $g$ to be specified, let this buyer have type set
$\typeset_{k+1}=\{0,1\}$, with
\[
  v_{k+1,0}\equiv0,\quad \typeprob_{k+1,0}=1-1/k,
  \qquad
  v_{k+1,1}=k \cdot g,\quad \typeprob_{k+1,1}=1/k.
\]
To motivate the exact form of $g$, let's first suppose that the online algorithm is greedy.
Moreover, assume the $k$ early buyers have distinct nonzero types, specified by vertices $J \subseteq U$ with $|J| =k$. The edges allocated to the first
$k$ buyers will be $D = \cup_{r \in J} \delta_{H}(r)$. For the final buyer, the edges
$M \setminus D = E(H - J)$ remain available to it, and so the total expected welfare given
$D$ is $|D|+g(M\setminus D) = m - |E(H-J)| + g(E(H-J))$. On the other hand, the ex-ante
benchmark can always coordinate its fractional solution to get $(1- 1/k) m + g(M)$.
This leads to the following comparison:
\begin{equation}
\label{eq:two-step-welfare-targets}
  \underbrace{m - |E(H-J)| +g(E(H-J))}_{\text{expected welfare of greedy, given $D$}}
  \qquad\text{and}\qquad
  \underbrace{(1-1/k)m+g(M)}_{\text{ex-ante value}}.
\end{equation}
For a constant $\beta$ to be specified, suppose that we ensure $g$
satisfies $g(E(H-J')) \le \beta m$ for all subsets $J' \subseteq U$ with $|J'| =k$,
while simultaneously imposing $g(M) \ge (\psi(\beta) - o(1)) m$, where $\psi$ is a function depending on $\beta$. Informally, we think of this as constraining each $g(E(H-J'))$ to be \textit{small} for the greedy algorithm, while ensuring $g(M)$ remains \textit{big} for the ex-ante benchmark. Since $|E(H-J)|/m \rightarrow 1/e$ as $k \rightarrow \infty$, such a choice of $g$
will allow us to bound the ex-ante competitive ratio of the greedy algorithm by
\begin{equation} \label{eqn:greedy_warm-up}
    \frac{1 - |E(H-J)|/m + \beta}{1 - 1/k + \psi(\beta) - o(1)} = (1+o(1)) \frac{1 - 1/e + \beta}{1+ \psi(\beta)}.
\end{equation}
A range of choices of $\beta \in [0,1]$ can be made to force the RHS of \eqref{eqn:greedy_warm-up} to be
strictly below $1/2$ for sufficiently large $k$. Our analysis uses the optimal choice of $\beta = (e-1)^2/e^3 \approx 0.1470$,
in which case $1-\frac1e+\beta=1-\frac{2}{e^2}+\frac{1}{e^3} \approx 0.7791$, and $1 + \psi(\beta) = 2-\frac{3}{e^2}+\frac{2}{e^3} \approx 1.694$, the ratio of which is the claimed upper bound of \Cref{thm:exante-two-step}.
While this explains our approach to selecting $g$ for bounding the greedy online algorithm,
we next state a more general version of the required properties of $g$ which will suffice
even for an online algorithm which is \textit{not} necessarily greedy. Without loss of generality, we assume that there is some $J \subseteq U$ with $|J| =k$ that contains the early buyers' nonzero types, such that the online algorithm selects $D \subseteq \cup_{r \in J} \delta_{H}(r)$ when processing the early buyers.

\begin{lemma} \label[lemma]{lem:final_valuation}
For every integer $k\ge2$, there is a normalised, monotone, subadditive
valuation $g:2^M\to\mathbb R_{\ge0}$ with the following properties. For every $J\in\binom Uk$ and every
$D\subseteq\bigcup_{r\in J}\delta_H(r)$,
\begin{equation}
\label{eq:two-step-key}
  |D|+g(M\setminus D)\le m\left(1-\frac{2}{e^2}+\frac{1}{e^3}+\frac1k\right).
\end{equation}
Moreover,
\begin{equation}
\label{eq:two-step-g-lower}
  g(M)\ge m\left(1-\frac{3}{e^2}+\frac{2}{e^3}-\frac{4}{k^{1/3}}\right).
\end{equation}
For each fixed $k$, the same valuation $g$ satisfies both
bounds for every permitted choice of $J$ and $D$.
\end{lemma}

\subsection{Deriving the upper bound from the valuation lemma}
\label{subsec:exante-two-step-input}

\begin{proof}[Proof of \Cref{thm:exante-two-step} using \Cref{lem:final_valuation}]
Fix $k\ge2$ and choose $g$ from the lemma. Use this valuation in the
distribution of buyer $k+1$ specified above. This completes the input:
all types are independent, each distribution has finite support,
and all valuations have the required properties.

Let us now fix an online algorithm, whose value on a particular instantiation
of the valuation functions $\vec v$ we denote by $\ALG(\vec v)$.
Our goal is to upper bound $\E[\ALG(\vec v)]$.
First note that without loss of generality,
we may assume that each \textit{early} buyer $1 \le i \le k$ of nonzero type $r \in U$ receives
only edges in $\delta_H(r)$, and a zero-type buyer receives nothing.
Let $\mathcal H_k$ be the history of the first $k$ buyers,
thereby recording these buyers' types, their respective allocations
of edge bundles $S_1,\ldots,S_k$, and all algorithmic randomness used before the final
arrival $k+1$. Given this history, set $D=\bigcup_{i=1}^k S_i$ and $R=M\setminus D$.
Since every allocated edge is worth one to its recipient early buyer,
\begin{equation*}
  \sum_{i=1}^k v_i(S_i)=\sum_{i=1}^k|S_i|=|D|.
\end{equation*}
The nonzero types specify at most $k$ distinct vertices. Extend them to a
$k$-vertex set $J$, adding arbitrary vertices when types repeat or are
zero. Then,
\[
  D\subseteq\bigcup_{r\in J}\delta_H(r),\qquad
  D\cap E(H-J)=\varnothing,\qquad E(H-J)\subseteq R.
\]
Thus $D$ satisfies the hypothesis of \eqref{eq:two-step-key}.
The final type is independent of $\mathcal H_k$. Therefore,
\begin{equation*}
\label{eq:two-step-last-expectation}
  \E[v_{k+1}(R)\mid\mathcal H_k]=\frac1k\,kg(R)=g(R).
\end{equation*}
Monotonicity bounds the final buyer's expected contribution by this
quantity, and giving it all remaining edges attains it. Observe
then that since the type of buyer $k+1$ is drawn independently of the
past $k$ buyers, \Cref{lem:final_valuation} implies that
\begin{equation*}
\label{eq:two-step-conditional}
  \begin{aligned}
    \E\!\left[\sum_{i=1}^{k+1}v_i(S_i)\,\middle|\,\mathcal H_k\right]
    &\le |D|+g(M\setminus D)\le m\left(1-\frac{2}{e^2}+\frac{1}{e^3}+\frac1k\right).
  \end{aligned}
\end{equation*}
The explicit error $1/k$ is uniform over the early history by
\Cref{lem:final_valuation}. After averaging over $\mathcal{H}_k$, we get that
\begin{equation}
\label{eq:two-step-online}
  \E[\ALG(\vec v)]\le m\left(1-\frac{2}{e^2}+\frac{1}{e^3}+\frac1k\right).
\end{equation}
We now define an ex-ante LP solution. Specifically,
set
\[
  x_{i,r,\delta_H(r)}=\frac{1-1/k}{k^2}
  \quad(i\in[k],\ r\in U),\qquad
  x_{k+1,1,M}=\frac1k,
\]
where all other variables are set to zero. Notice that
for each buyer $i \in [k+1]$, the type constraints immediately hold. On the other hand, each edge $e$ has $k$
vertices and so
\[
  \sum_{r \in e} \sum_{i=1}^k  x_{i,r, \delta_H(r)} + x_{k+1,1,M}
  = k\,k\,\frac{1-1/k}{k^2}+\frac1k=1.
\]
By symmetry and counting incidences,
$
  |\delta_H(r)|=\frac{k}{|U|}m=\frac mk.
$
The value of the ex-ante LP solution is therefore
\begin{equation}
\label{eq:two-step-lp}
  \mathrm{LP}(1)^*
  =k(1-1/k)\frac mk+\frac1k\,kg(M)
  =(1-1/k)m+g(M).
\end{equation}
The equality with the optimum holds because this feasible solution gives
the type of every arrival its maximum possible value. Monotonicity and the type
constraints bound every feasible objective by
$\sum_{i,\tau}\typeprob_{i,\tau}v_{i,\tau}(M)$, which this solution attains.
Using \eqref{eq:two-step-g-lower} and \eqref{eq:two-step-lp}, we conclude that
\begin{equation}
\label{eq:two-step-benchmark}
  \mathrm{LP}(1)^*\ge
  m\left(2-\frac{3}{e^2}+\frac{2}{e^3}-\frac1k-\frac{4}{k^{1/3}}\right).
\end{equation}
The term $1/k$ comes from the early buyers, and $4/k^{1/3}$ comes from
the lower bound on $g(M)$. By taking $k$ sufficiently large,
we can divide \eqref{eq:two-step-online} by \eqref{eq:two-step-benchmark}, to get
that
\begin{equation}
\label{eq:two-step-final-ratio}
  \frac{\E[\ALG(\vec v)]}{\mathrm{LP}(1)^*}
  \le
  \frac{1-2e^{-2}+e^{-3}+1/k}
       {2-3e^{-2}+2e^{-3}-1/k-4/k^{1/3}}
  \;\longrightarrow\;
  \frac{e^3-2e+1}{2e^3-3e+2}=\rho \quad \text{as $k \rightarrow \infty$.}
\end{equation}
For every $\eta>0$, we can therefore choose a sufficiently large finite
$k$ for which $\E[\ALG(\vec v)]/\mathrm{LP}(1)^*$ in \eqref{eq:two-step-final-ratio} is at most $\rho+\eta$.
\end{proof}

\subsection{Constructing the subadditive valuation}
\label{subsec:exante-two-step-g}

Fix $k\ge2$ and set
\[
  \beta=\frac{(e-1)^2}{e^3}=\frac1e(1-e^{-1})^2 \approx 0.1470.
\]
We present the construction for this optimal choice of $\beta$.
The identities
\[
  1-\frac1e+\beta=1-\frac{2}{e^2}+\frac{1}{e^3} \approx 0.7791,
  \qquad
  (1-e^{-1})^2+2\beta=1-\frac{3}{e^2}+\frac{2}{e^3} \approx 0.694
\]
identify the leading terms in \eqref{eq:two-step-key} and
\eqref{eq:two-step-g-lower}, respectively.

\paragraph{Motivation from the early allocations.}
As in the theorem proof, assume each early buyer receives only edges
incident to its type vertex, and zero-valued buyers receive nothing.
Let $J$ contain all nonzero early type vertices, extending it to size
$k$ when necessary, and let $D$ be the union of the early allocations.
Every edge in $D$ meets $J$, so the remaining edges for buyer $k+1$ consist of $E(H-J)$ together with any unallocated edges meeting $J$.
Suppose now that we force $g$ to be subadditive and satisfy:
\begin{equation} \label{eqn:motivated_def_of_g}
  g(E(H-J'))\le\beta m\quad \text{for all \,} J'\in\binom Uk,
  \qquad g(\{e\})\le1\quad \text{for all \,} e\in M.
\end{equation}
Here the first requirement was previously motivated in terms of bounding the greedy algorithm.
The second requirement on edges is used to ensure that the greedy algorithm is optimal on our input. Specifically, since $D \subseteq \cup_{r \in J}\delta_H(r)$,
\begin{align}
  |D|+g(M\setminus D)
  & \le |D|+g(E(H-J)) + g((M\setminus D)\setminus E(H-J)) \notag \\
  & \le |D| + \beta m + |(M \setminus D) \setminus E(H-J)| \notag \\
  & = |D| + \beta m+ m - |D| -|E(H-J)| = \beta m + m - |E(H-J)|. \label{eqn:motivated_inequality_g}
\end{align}
Here the first inequality uses subadditivity, the second applies \eqref{eqn:motivated_def_of_g}, and the final equality uses that $D$
and $E(H-J)$ are disjoint. Observe that \eqref{eqn:motivated_inequality_g} is also an upper bound on the greedy welfare in \eqref{eq:two-step-welfare-targets}. We will show the normalised edge count $|E(H-J)|/m$ satisfies
$|E(H-J)|/m\ge e^{-1}-1/k$ in the formal proof of
\Cref{prop:two-step-residual}. Applied to
\eqref{eqn:motivated_inequality_g}, this gives \eqref{eq:two-step-key}.

At the same time, we want $g(M)$ to be large for
\eqref{eq:two-step-g-lower}. We therefore choose $g$ to be the
\emph{pointwise largest normalised, monotone, subadditive valuation}
satisfying \eqref{eqn:motivated_def_of_g}. This choice is realised by the
minimum-cost covering valuation defined below. The remaining question is whether these restrictions still
permit a sufficiently large value for $g(M)$, thereby allowing us to prove \eqref{eq:two-step-g-lower}.

\paragraph{The covering pieces and the definition of $g$.}
For every $k$-vertex set $J\subseteq U$, allow the edge set $E(H-J)$
as a \emph{bulk covering piece} of cost $\beta m$. Also allow every
singleton edge $\{e\}$ as a \emph{singleton piece} of cost one:
\[
\renewcommand{\arraystretch}{1.2}
\begin{array}{c@{\qquad}c}
  \text{edges covered}&\text{cost}\\\hline
  E(H-J),\quad J\in\binom Uk&\beta m\\
  \{e\},\quad e\in M&1.
\end{array}
\]
For $S\subseteq M$, define $g(S)$ as the minimum cost of pieces whose
union contains $S$. Extra edges outside $S$ may also be covered, but each
edge of $S$ must belong to at least one selected piece. These costs define the valuation,
and we can equivalently state it as follows:
\begin{equation}
\label{eq:two-step-g}
  g(S)=\min_{\substack{q\in\mathbb Z_{\ge0}\\
                       J_1,\ldots,J_q\in\binom Uk}}
       \left\{q\beta m+
       \left|S\setminus\bigcup_{\ell=1}^q E(H-J_\ell)\right|\right\}.
\end{equation}
Here $q$ counts only bulk pieces. Once they are fixed, every edge of $S$
outside their union is covered by its singleton piece. For $q=0$, the
cost is $|S|$. Repeating a bulk piece never helps, so a minimum exists
over finitely many choices. This is a weighted version of the set-cover
valuation construction used by Feige~\cite{exante-feige2009}; see also
Bhawalkar and Roughgarden~\cite{exante-bhawalkar-roughgarden2011}.

\Cref{prop:two-step-residual} first verifies the valuation properties and
proves the bound~\eqref{eq:two-step-key}. In \Cref{prop:two-step-uncovered},
for an arbitrary choice of $k$-vertex subsets $J_1, \ldots, J_q$, we then establish a lower bound on the number of edges of $M$ not in the union of $E(H - J_1), \ldots, E(H - J_q)$. This is required to lower bound the $\left|M \setminus\bigcup_{\ell=1}^q E(H-J_\ell)\right|$ term in  \eqref{eq:two-step-g} for $S = M$.
\Cref{prop:two-step-full-value} then uses this to derive the lower bound on $g(M)$ as in
\eqref{eq:two-step-g-lower}. A short proof at the end combines
these propositions to complete \Cref{lem:final_valuation}.

\begin{proposition}[Valuation properties and the residual bound]
\label[proposition]{prop:two-step-residual}
The function $g$ defined in \eqref{eq:two-step-g} is normalised, monotone,
and subadditive. For every $k\ge2$, every $J\in\binom Uk$, and every
$D\subseteq\bigcup_{r\in J}\delta_H(r)$,
\[
  |D|+g(M\setminus D)
  \le \beta m+m-|E(H-J)|
  \le m\left(1-\frac{2}{e^2}+\frac{1}{e^3}+\frac1k\right).
\]
In particular, it satisfies \eqref{eq:two-step-key} with the same
explicit error $1/k$ for all $J$ and $D$.
\end{proposition}
\begin{proof}
The empty cover gives $g(\varnothing)=0$, and all costs are nonnegative.
Every cover of a set also covers its subsets, proving monotonicity.
Combining minimum-cost covers of $S$ and $T$ covers $S\cup T$ at cost
at most $g(S)+g(T)$, proving subadditivity. A piece appearing in both
covers need only be paid for once.

Fix $J$ and $D$ as in the statement. Since $D$ is disjoint from
$E(H-J)$, cover $M\setminus D$ using this single bulk piece and
singleton pieces for all other remaining edges. The cost of that cover
is
\[
  \beta m+|(M\setminus D)\setminus E(H-J)|
  =\beta m+m-|E(H-J)|-|D|.
\]
As $g$ is the minimum covering cost, adding $|D|$ proves the first
inequality. It remains to estimate the number of edges avoiding $J$.
Every $k$-vertex set $J$ leaves exactly $\binom{k^2-k}{k}$ edges, so
\[
  \frac{|E(H-J)|}{m}
  =\prod_{t=0}^{k-1}\frac{k^2-k-t}{k^2-t}.
\]
Replacing the factors one at a time gives
\[
  0\le (1-1/k)^k-\frac{|E(H-J)|}{m}
  \le\sum_{t=0}^{k-1}\frac{t}{k(k^2-t)}
  \le\frac1{2k}.
\]
The standard bounds
\[
  (1-1/k)^k\le e^{-1}\le(1-1/k)^{k-1}
\]
also give $e^{-1}-(1-1/k)^k\le1/(ek)$. Consequently,
\begin{equation}
\label{eq:two-step-residual-asymptotic}
  0\le e^{-1}-\frac{|E(H-J)|}{m}
  \le\frac1{ek}+\frac1{2k}\le\frac1k.
\end{equation}
Substituting into the first inequality and using
$1-e^{-1}+\beta=1-2e^{-2}+e^{-3}$ proves the proposition.
\end{proof}

\paragraph{The remaining task: lower-bound every full cover.}
We have proved \eqref{eq:two-step-key}. To prove
\eqref{eq:two-step-g-lower}, we must show that \emph{every} cover of $M$
has sufficiently large cost.
Fix bulk pieces $E(H-J_1),\ldots,E(H-J_q)$. An edge remains uncovered
precisely when it meets every corresponding vertex set:
\begin{equation}
\label{eq:two-step-uncovered-event}
  e\notin\bigcup_{\ell=1}^q E(H-J_\ell)
  \quad\Longleftrightarrow\quad
  e\cap J_\ell\ne\varnothing\quad\text{for every }\ell\in[q].
\end{equation}
Indeed, the $\ell$-th piece contains exactly the edges avoiding
$J_\ell$. If an edge avoids even one $J_\ell$, that piece covers it;
it escapes all the pieces exactly when it meets all the vertex sets.
The sets $J_\ell$ may overlap or repeat.

Our goal is to estimate how many edges satisfy \eqref{eq:two-step-uncovered-event} as a function of $q$.
The next two propositions establish a counting estimate of this quantity.
We do this by drawing an edge $e\in E(H)$ uniformly at random and
lower-bounding the probability that it satisfies \eqref{eq:two-step-uncovered-event}.
It will be convenient to couple this random edge with an auxiliary random vertex set $X \subseteq U$ that includes
each vertex independently with probability slightly below $1/k$. The following argument is standard in random graphs
(see \cite[Section~1.1, pp.~4--5]{exante-frieze-karonski2016}), and we include it for completeness since the proof is short:
\begin{proposition}
\label[proposition]{prop:two-step-undersampling}
Let $X\subseteq U$ include each vertex independently with probability
$p=(1-k^{-1/3})/k$. There is a coupling of $X$ with a uniformly random
edge $e\in\binom Uk$ such that
\[
  \Pr[e \supseteq X] \ge 1 - k^{-1/3}.
\]
Consequently, for every increasing family $\mathcal F\subseteq 2^U$,
\begin{equation}
\label{eq:two-step-monotone-comparison}
  \Pr[e\in\mathcal F]\ge\Pr[X\in\mathcal F]-k^{-1/3}.
\end{equation}
Here increasing means that $A\in\mathcal F$ and $A\subseteq B\subseteq U$
imply $B\in\mathcal F$.
\end{proposition}
\begin{proof}
We first draw $X$ as in the proposition statement.
Clearly,
$\E|X|=k-k^{2/3}$ and $\operatorname{Var}(|X|)\le k$,
and so Chebyshev's inequality gives
\begin{equation}\label{eqn:cheb_estimate}
  \Pr[|X|>k]\le\frac{k}{(k^{2/3})^2}=k^{-1/3}.
\end{equation}
To define the random edge $e$, we distinguish two cases, depending on $|X|$. If $|X|\le k$, extend $X$ to a $k$-set $e$ by choosing a uniformly
random $(k-|X|)$-subset of $U\setminus X$. In this case,
$X \subseteq e$. Otherwise, if $|X| > k$, we give up on the coupling,
and simply draw $e$ uniformly from $\binom Uk$. It is not hard to show that $e$ is uniform on $\binom Uk$. Moreover,
$X\subseteq e$ whenever $|X|\le k$ by construction, so \eqref{eqn:cheb_estimate} gives
\begin{equation}\label{eqn:containment}
  \Pr[e \supseteq X] \ge 1 - k^{-1/3}.
\end{equation}
For an increasing family $\mathcal F$, the events $X\in\mathcal F$
and $X\subseteq e$ imply $e\in\mathcal F$. Thus,
\[
  \Pr[e\in\mathcal F]
  \ge\Pr[X\in\mathcal F]-\Pr[X\nsubseteq e]
  \ge\Pr[X\in\mathcal F]-k^{-1/3},
\]
where the last inequality applies \eqref{eqn:containment}.
\end{proof}

\begin{proposition}
\label[proposition]{prop:two-step-uncovered}
For every $k\ge2$, every integer $q\ge1$, and every
$J_1,\ldots,J_q\in\binom Uk$,
\begin{equation}
\label{eq:two-step-uncovered}
  \frac1m\left|M\setminus\bigcup_{\ell=1}^q E(H-J_\ell)\right|
  \ge (1-e^{-1})^q-\frac{4}{k^{1/3}}.
\end{equation}
The error depends only on $k$: it is uniform over $q$ and the vertex sets $J_1,\ldots,J_q$.
\end{proposition}
\begin{proof}
Let $\mathcal F$ be the family of vertex sets meeting every $J_\ell$ for $\ell =1,\ldots, q$.
That is, $$\mathcal{F}
  = \left\{S\subseteq U :
      S\cap J_\ell\ne\varnothing
      \text{ for every }\ell\in[q]\right\}.$$
Clearly, this is an increasing family. A uniformly random edge belongs to $\mathcal F$
precisely when it is uncovered by the chosen bulk pieces, by
\eqref{eq:two-step-uncovered-event}. Thus, we can apply
\Cref{prop:two-step-undersampling} with
$p=(1-k^{-1/3})/k$ to get
\begin{equation}\label{eqn:dervied_independent_bound}
  \frac1m\left|M\setminus\bigcup_{\ell=1}^q E(H-J_\ell)\right|
  \ge\Pr[X\in\mathcal F]-k^{-1/3}.
\end{equation}
Under the independent law of $X \subseteq U$ where each vertex is included in $X$ independently with probability $p$, the events
$\{X\cap J_\ell\ne\varnothing\}$ over $\ell =1 ,\ldots q$ are increasing.
Moreover, each event has probability $1-(1-p)^k$. The product-measure case of FKG
\cite[Proposition~1]{exante-fkg1971} therefore yields
\begin{equation}
\label{eq:two-step-independent}
  \Pr[X\in\mathcal F]\ge[1-(1-p)^k]^q.
\end{equation}
Put $u=1-(1-p)^k$. Since $|a^k-b^k|\le k|a-b|$ for
$a,b\in[0,1]$,
\[
  u\ge1-(1-1/k)^k-k^{-1/3}
    \ge1-e^{-1}-k^{-1/3}.
\]
For $0\le b\le a<1$, the geometric-sum formula gives
$a^q-b^q\le(a-b)/(1-a)$, uniformly over $q\ge1$.
Applying this with $a=1-e^{-1}$ and $b=\min\{u,a\}$ yields
\[
  u^q\ge(1-e^{-1})^q-e k^{-1/3}.
\]
Combining this with \eqref{eqn:dervied_independent_bound} and
\eqref{eq:two-step-independent} gives
\[
  \frac1m\left|M\setminus\bigcup_{\ell=1}^q E(H-J_\ell)\right|
  \ge(1-e^{-1})^q-(e+1)k^{-1/3}
  \ge(1-e^{-1})^q-4k^{-1/3}.
\]
\end{proof}

\begin{proposition}[Full-set bound]
\label[proposition]{prop:two-step-full-value}
For every $k\ge2$, every cover of $M$ by the allowed pieces has cost
at least
\[
  m\left(1-\frac{3}{e^2}+\frac{2}{e^3}-\frac{4}{k^{1/3}}\right).
\]
Consequently, $g$ satisfies \eqref{eq:two-step-g-lower}.
\end{proposition}
\begin{proof}
Consider an arbitrary cover of $M$ specified by $q$ bulk pieces $E(H-J_1), \dots , E(H-J_q)$ defined via $k$-vertex subsets
$J_1, \ldots , J_q$, and singleton pieces for the remaining edges $M \setminus \bigcup_{\ell=1}^{q} E(H-J_{\ell})$.
By \Cref{prop:two-step-uncovered}, its cost $C$ normalised by $m$ is at least
\[
  \frac{C}{m} \ge q\beta+(1-e^{-1})^q-\frac4{k^{1/3}},
\]
where the same bound is immediate for $q=0$.
The sequence $q\mapsto q\beta+(1-e^{-1})^q$ is convex, and our
choice of $\beta$ makes its values at $q=2$ and $q=3$ equal. Thus,
\begin{equation}
\label{eq:two-step-cost-min}
  \min_{q\in\mathbb Z_{\ge0}}
  \bigl\{q\beta+(1-e^{-1})^q\bigr\}
  =2\beta+(1-e^{-1})^2
  =1-\frac3{e^2}+\frac2{e^3}.
\end{equation}
The claimed lower bound therefore holds for every cover and hence
for $g(M)$.
\end{proof}

\begin{proof}[Proof of \Cref{lem:final_valuation}]
Use the fixed covering valuation $g$ defined in \eqref{eq:two-step-g}.
\Cref{prop:two-step-residual} proves normalisation, monotonicity,
subadditivity, and \eqref{eq:two-step-key}.
\Cref{prop:two-step-full-value}  proves
\eqref{eq:two-step-g-lower}. The errors are the explicit quantities
$1/k$ and $4/k^{1/3}$, respectively, and are uniform over every permitted
choice of vertex sets and allocations. This completes the lemma.
\end{proof}

\section*{AI Disclosure}

The authors used GPT-6 Astra for assistance in deriving both the existence and construction of the RSGs for \Cref{lem:capped-fixed-point}. In particular, a much more complicated version of the vanishing cap error argument of \Cref{sec:Vanishing-Cap-Error} was initially obtained by GPT-6 Astra. After several subsequent iterations, the proof was considerably simplified for presentation. The ex-ante upper bound result, \Cref{thm:exante-two-step}, was also obtained through interactions with GPT-6 Astra, and subsequently modified and cast in the language of hypergraphs to improve the presentation. Finally, the i.i.d. upper bound result, \Cref{thm:iid-subadditive-upper-bound}, was discovered by GPT-6.2 Astra.
AI tools were also used for assistance with writing. The authors have checked the arguments and take full responsibility for all content of the paper.

\section*{Acknowledgements}

The authors would like to thank Sahil Singla for helpful discussions.

{\bibliographystyle{alpha} \bibliography{refs}
}

\appendix

\section{Missing Proofs on the Vanishing Cap Error}\label{sec:Vanishing-Cap-Error-missing-proofs}

\overshooting*
\begin{proof}[Proof of \Cref{lem:bound-overshoot}]
    Let $i\in [n]$ and $j\in [m]$ be arbitrary and fix $1\leq h <N$. By the distributional guarantee of \Cref{lem:capped-fixed-point} and the independence between the tentative bundle and reference profiles, we have that $q_{ij}(h+1)=\pi_{ij}\Pr[\Theta_{ij}\geq h]$. Let $b'$ and $b''$ be two i.i.d. score profiles and $p'$ and $p''$ be the two reference thresholds obtained from $b'$ and $b''$, respectively. Write $H_{i,j}'=H_{i,j}(b')$,
$H_{i,j}''=H_{i,j}(b'')$, and
$\Theta_{i,j}=\Theta_{i,j}(b',b'')$. Note that the event $\Theta_{ij}\geq h$ occurs in three disjoint cases.
    First, if $p_{j}'\geq h$ and $p_j''\geq h$. This occurs with  probability $(1-\alpha_{ij}(h)\beta_{ij}(h))^2$. Second, if $p_j'<h\leq H_{ij}''$ or, symmetrically, $p_j''<h\leq H_{ij}'$. These occur with cumulative probability $2\alpha_{ij}(h)\beta_{ij}(h)(1-\alpha_{ij}(h))$.
    Third, $p_j'<H_{ij}''< h\leq \max_{k\geq i} b_{kj}''$ or, symmetrically, $p_j''< H_{ij}'< h\leq \max_{k\geq i} b_{kj}'$. This occurs with probability $2(1-\beta_{ij}(h))\Pr[p_j'< H_{ij}''<h]$. Hence, we see that
    \begin{equation}\label{eq:theta-height-bound}\Pr[\Theta_{ij}\geq h]=(1-\alpha_{ij}(h)\beta_{ij}(h))^2+2\alpha_{ij}(h)\beta_{ij}(h)(1-\alpha_{ij}(h))+2(1-\beta_{ij}(h))\Pr[p_j'< H_{ij}''<h].\end{equation}
    Since $\max_{k\geq i}b_{kj}'<H_{ij}''<h$ implies $\max_{k\geq i}b_{kj}'<h$, we see that the last factor can be upper bounded by $\beta_{ij}(h)\Pr[H_{ij}'<H_{ij}''<h]$.
    Using independence, we bound the last probability factor from Equation~\eqref{eq:theta-height-bound} as follows:
    $$\begin{aligned}\Pr[p_j'< H_{ij}''<h]&\leq \beta_{ij}(h)\Pr[H_{ij}'< H_{ij}''<h]\\
    &=\frac12\beta_{ij}(h)\left(\Pr[H_{ij}'< H_{ij}''<h]+\Pr[H_{ij}''< H_{ij}'<h]\right)\\
    &=\frac12 \beta_{ij}(h)(\alpha_{ij}(h)^2-\Pr[H_{ij}'=H_{ij}''<h])\\
    &\leq \frac12 \beta_{ij}(h)(\alpha_{ij}(h)^2-\rho_{ij}^2),
    \end{aligned}$$
    where the last inequality follows by definition of $\rho_{ij}$. Substituting this bound into Equation~\eqref{eq:theta-height-bound}, multiplying by $\pi_{ij}$ and slightly rewriting then gives
    \begin{equation}\label{eq:q-bound}q_{ij}(h+1)\leq \pi_{ij}(1-\alpha_{ij}(h)^2\beta_{ij}(h)-\rho_{ij}^2\beta_{ij}(h)(1-\beta_{ij}(h))).\end{equation}
    Multiplying the inequality in Equation~\eqref{eq:q-bound} by $\alpha_{ij}(h)$ and using the definition of $s_j(h)$, we obtain
    \begin{equation}\label{eq:overshoot-prob-bound1}
        \alpha_{ij}(h)q_{ij}(h+1)\leq \pi_{ij}\left(\alpha_{ij}(h)-s_j(h)\alpha_{ij}(h)^2-s_j(h)\rho_{ij}^2\left(1-\frac{s_j(h)}{\alpha_{ij}(h)}\right)\right).
    \end{equation}
    As $0<s_j(h)\leq \alpha_{ij}(h)\leq 1$, the following (in)equalities are immediate:
    $$\begin{aligned}\alpha_{ij}(h)-s_j(h)\alpha_{ij}(h)^2&=(1-s_j(h))\alpha_{ij}(h)+s_j(h)\alpha_{ij}(h)(1-\alpha_{ij}(h))\\
    &\leq (1-s_j(h))\alpha_{ij}(h)+s_j(h)(1-\alpha_{ij}(h))\\
    &=s_j(h)+(1-2s_j(h))\alpha_{ij}(h),
    \end{aligned}$$
    and
    $$f_{ij}(h)=\alpha_{ij}(h)-s_j(h)\leq 1-\frac{s_j(h)}{\alpha_{ij}(h)}.$$
    Applying the two previously derived inequalities to the inequality in Equation~\eqref{eq:overshoot-prob-bound1} and rewriting using $f_{ij}(h)=\alpha_{ij}(h)-s_j(h)$ gives
    \begin{align}\label{eq:bound-alpha1}\alpha_{ij}(h)q_{ij}(h+1)&\leq \pi_{ij}\left(s_j(h)+(1-2s_j(h))\alpha_{ij}(h)-s_j(h)\rho_{ij}^2f_{ij}(h)\right)\nonumber\\
    &=\pi_{ij}\left(2s_j(h)(1-s_j(h))-(2s_j(h)-1+s_j(h)\rho_{ij}^2)f_{ij}(h)\right).\end{align}
    Now, adding
    $$\pi_{ij}(1-2s_j(h)+s_j(h)^2)(1-s_j(h))-\pi_{ij}(1-2s_j(h)+s_j(h)^2)f_{ij}(h)=\pi_{ij}(1-s_j(h))^2(1-\alpha_{ij}(h))\geq 0$$
    to the RHS of the inequality in Equation~\eqref{eq:bound-alpha1} and grouping the terms yields
    $$\alpha_{ij}(h)q_{ij}(h+1)\leq \pi_{ij}\left((1+s_j(h)^2)(1-s_j(h))-(s_j(h)^2+s_j(h)\rho_{ij}^2)f_{ij}(h)\right),$$
    as desired.
\end{proof}

\conversioncalculus*
\begin{proof}[Proof of \Cref{lem:conversion-to-analysis}]
    Fix $j\in [m]$ and $1\leq h <N$, and set $s = s_j(h)$. Assume $\pi_{ij}>0$ for at least one buyer. If $\pi_{ij}=0$ for all buyers, then the bound is immediate as $Q_j(h)=Q_j(h+1)=0$, $s=1$, and $f=y=k=0$.

    Assume w.l.o.g. that $\pi_{ij}>0$ for all $i$ as otherwise we simply look at the subset of buyers for which this is the case. Recall the functions defined in Section~\ref{sec:Vanishing-Cap-Error}. Since $f$ is decreasing, we have $f(t)\leq f_{ij}(h)$ on $(t_i,t_{i+1})$. Thus, the inequality from Equation~\eqref{eq:almost-differential} becomes
    \begin{equation}\label{eq:slope-alpha}
        f'(t)\geq (s^2+s\rho_{ij}^2)f(t)-(1+s^2)(1-s)-k(t).
    \end{equation}
    On $[T,1]$, we have $f=k=0$ and $g_2\leq0$, so the differential inequality also holds there. Observe that $f(0)=1-s$, $f(1)=0$ and that $f$ is piecewise linear on a bounded interval. Furthermore, $g_1$ and $g_2$ are piecewise constant functions and thus integrable. Moreover, $g_1$ is nonnegative almost everywhere. The inequality from Equation~\eqref{eq:slope-alpha} now shows that $f'(t)\geq g_1(t)f(t)+g_2(t)-k(t)$ for almost all $t\in [0,1]$.

    Consider the differential equation $y'(t)=g_1(t)y(t)+g_2(t)$ with initial condition $y(0)=1-s$. Since $g_1$ and $g_2$ are piecewise constant, we can consecutively solve this differential equation on each piece by choosing the initial condition for the current piece to match with the solution's final value on the previous piece. This will give an absolutely continuous solution $y:[0,1]\to \mathbb R$ to the differential equation. Now, taking the difference between the differential equation for $y$ and the differential inequality for $f$ yields
    $$(y(t)-f(t))'\leq (y(t)-f(t))g_1(t)+k(t).$$
    Using the integrating factor method with $\exp\left(-\int_0^tg_1(x)dx\right)$, we see that, for almost all $t\in [0,1]$,
    $$\left(\exp\left(-\int_0^tg_1(x)dx\right)(y(t)-f(t))\right)'\leq \exp\left(-\int_0^tg_1(x)dx\right)k(t).$$
    Since $g_1$ is piecewise constant, its antiderivative will be continuous and piecewise linear. As $f$ is also continuous and piecewise linear, we conclude that the product $\exp\left(-\int_0^tg_1(x)dx\right)(y(t)-f(t))$ is absolutely continuous as each individual factor is absolutely continuous. Integrating both sides from 0 to 1 and using that $f(0)=y(0)=1-s$ and $f(1)=0$ gives
    \begin{equation}\label{eq:Q-compare-to-y}
        \exp\left(-\int_0^1g_1(x)dx\right)y(1)\leq\int_0^1\exp\left(-\int_0^tg_1(x)dx\right)k(t)dt \leq \int_0^1k(t)dt =Q_j(h)-Q_j(h+1),
    \end{equation}
    as desired.
\end{proof}

\randomcalculus*
\begin{proof}[Proof of \Cref{lem:random-calculus-fact}]
    Fix $s=s_j(h)\in(0,1]$ and recall the functions defined in Section~\ref{sec:Vanishing-Cap-Error}. If $s=1$, then $y=0$ and the bound is immediate. Otherwise, as in the proof of Lemma~\ref{lem:conversion-to-analysis}, we may omit buyers with $\pi_{ij}=0$.
    Let $\rho$ be the linear interpolation of the points
    $(t_i,\rho_{ij})_{i\in[n+1]}$ on $[0,T]$, extended by
    $\rho(t)=\rho(T)e^{T-t}$ on $[T,1]$. For $t\in (t_i,t_{i+1})$,
    \begin{equation}\label{eq:slope-rho}\rho'(t)=\frac{\rho_{(i+1)j}-\rho_{ij}}{t_{i+1}-t_{i}}=\frac{(1-\pi_{ij})\rho_{ij}-\rho_{ij}}{\pi_{ij}}=-\rho_{ij}\leq -\rho(t),\end{equation}
    where the last inequality uses that $\rho_{ij}$ is decreasing in $i$ and thus the linear interpolation $\rho(t)$ is a piecewise linearly decreasing function. On $[T,1]$, the extension $\rho(t)=\rho(T)e^{T-t}$ satisfies $\rho'(t)=-\rho(t)$. Hence, we find that $\rho(t)\leq e^{-t}$ for all $t\in[0,1]$.

    Applying the integrating factor method to the differential equation for $y$ gives
    $$\left(\exp\left(-\int_0^tg_1(x)dx\right)y(t)\right)'= \exp\left(-\int_0^tg_1(x)dx\right)g_2(t).$$
    Integrating both sides from 0 to 1 and using that $y(0)=1-s$ yields
    \begin{align}\label{eq:just-y}
        \exp\left(-\int_0^1g_1(x)dx\right)y(1)&=y(0)+\int_0^1\exp\left(-\int_0^tg_1(x)dx\right)g_2(t)dt\nonumber\\
        &=1-s-(1-s)(1+s^2)\int_0^1\exp\left(-\int_0^tg_1(x)dx\right)dt\nonumber\\
        &=(1-s)\left(1-(1+s^2)\int_0^1\exp\left(-\int_0^tg_1(x)dx\right)dt\right).
    \end{align}
    Let us now focus on simplifying the remaining integral expression.
    Since, for $t\in (t_i,t_{i+1})$, $\rho_{ij}^2\geq \rho_{ij}\rho(t)=-\frac12(\rho(t)^2)'$, and, on $[T,1]$, $\rho(T)^2\geq\rho(t)^2=-\frac12(\rho(t)^2)'$, we find that
    $$\int_0^xg_1(y)dy\geq \int_0^x\left(s^2-\frac12s(\rho(y)^2)'\right)dy= s^2x+\frac12s(1-\rho(x)^2)\geq s^2x+\frac12s(1-e^{-2x}).$$
    Using $J_s(t):=\exp\left(-s^2t-\frac12s(1-e^{-2t})\right)$ in Equation~\eqref{eq:just-y}, we obtain
    $$\exp\left(-\int_0^1g_1(x)dx\right)y(1)\geq (1-s)F(s),\qquad F(s):=1-(1+s^2)\int_0^1J_s(t)dt.$$
    It remains to prove that $F(s)\geq2cs$ for a universal constant $c>0$.
    Define $R(t):=(1+t)e^{-2t}-(1-t)$ and notice that $J_s'(t)=-s(s+e^{-2t})J_s(t)$. Since $R(0)=0$ and for $t>0$, $R'(t)=1-(1+2t)e^{-2t}>0$
    as $1+2t<e^{2t}$, we see that $R(t)>0$ for $t>0$. Now, consider the expression $(1-t^2)J_s(t)$. At $t=0$, this is equal to 1, and at $t=1$, its value is 0, so we see that
    $$1=-\int_0^1\left((1-t^2)J_s(t)\right)'dt=\int_0^1\left(2t+s^2-t^2s^2+(1-t^2)se^{-2t}\right)J_s(t)dt.$$
    Using this in combination with $(1-t^2)e^{-2t}=(1-t)R(t)+(1-t)^2$, we rewrite $F(s)$ as
    \begin{align}\label{eq:F-integral}F(s)&=\int_0^1\left(2t-t^2s^2+(1-t^2)se^{-2t}-1\right)J_s(t)dt\nonumber\\
    &=\int_0^1\left(2t-t^2s^2+(1-t)sR(t)+s(1-t)^2-1\right)J_s(t)dt\nonumber\\
    &=\int_0^1\left(2t-t^2s^2+s(1-t)^2-1\right)J_s(t)dt+s\int_0^1(1-t)R(t)J_s(t)dt\nonumber\\
    &=(1-s)\int_0^1(-1+2t+st^2)J_s(t)dt+s\int_0^1(1-t)R(t)J_s(t)dt.\end{align}
    From here, we integrate by parts the first term. It helps to express $-1+2t+st^2$ in terms of a derivative. To this end, note that
    $$-(t(1-t)(1+st))'=-(1-t)(1+st)+t(1+st)-st(1-t)=(-1+2t+st^2)+2st^2-2st.$$
    Hence, using that $t(1-t)$ is 0 at both limits of the integral, we find for the first term that
    \allowdisplaybreaks
    \begin{align*}\int_0^1(-1+2t+st^2)J_s(t)dt&=\int_0^1\left(-(t(1-t)(1+st))'+2st(1-t)\right)J_s(t)dt\\
    &=\int_0^1 2st(1-t)J_s(t)dt+\int_0^1t(1-t)(1+st)J_s'(t)dt\\
    &=\int_0^1t(1-t)\left(2sJ_s(t)+(1+st)J_s'(t)\right)dt\\
    &=\int_0^1t(1-t)s\left(2-(1+st)(s+e^{-2t})\right)J_s(t)dt\\
    &\geq \int_0^1t(1-t)s\left(2-(1+t)(1+e^{-2t})\right)J_s(t)dt\\
    &=\int_0^1t(1-t)s\left(1-t-(1+t)e^{-2t}\right)J_s(t)dt\\
    &=-\int_0^1t(1-t)sR(t)J_s(t)dt.\end{align*}
    Substituting this lower bound into the first term of Equation~\eqref{eq:F-integral} then gives
    $$F(s)\geq -(1-s)\int_0^1t(1-t)sR(t)J_s(t)dt+s\int_0^1(1-t)R(t)J_s(t)dt=s\int_0^1(1-t)\left(1-t(1-s)\right)R(t)J_s(t)dt.$$
    Now, since $0\leq s\leq 1$ and $0\leq t\leq 1$, we easily see that
    $$J_s(t)=\exp\left(-s^2t-\frac12s\left(1-e^{-2t}\right)\right)\geq \exp\left(-1-\frac12\right)=e^{-\frac32}>0.$$
    Furthermore, using that $s\geq 0$, we see that $1-t(1-s)\geq 1-t$, proving that
    \begin{equation}\label{eq-F-lower-bound}
        F(s)\geq se^{-\frac32}\int_0^1(1-t)^2R(t)dt,
    \end{equation}
    where we choose $2c:=e^{-\frac32}\int_0^1(1-t)^2R(t)dt>0$.
    This proves the desired lower bound on $\exp(-\int_0^1g_1(x)dx)y(1)$.
\end{proof}

\section{Extension to the prophet benchmark}
\label{sec:prophet-extension}
In this section, we extend the argument of \Cref{sec:exante-two-step}
to hold against the prophet benchmark. Our online allocation input is
again based on a hypergraph; however, the early buyers now have i.i.d.\
XOS valuations. For these buyers alone, the construction recovers the
$1-1/e$ upper bound of Esfandiari and
Hajiaghayi~\cite[Section~9]{esfandiari2026prophetsecretarymatroidsxos}
as $k\to\infty$. We combine these buyers with essentially the same
weighted covering construction for the final buyer as in
\Cref{sec:exante-two-step}, and the remaining argument proceeds almost
identically.

\begin{theorem}
\label{thm:prophet-extension}
Let
\[
  \rho=\frac{e^3-2e+1}{2e^3-3e+2}
       \approx 0.46004.
\]
For every $\eta>0$, there is an input with subadditive valuations $\vec v$ and prophet benchmark $\E[\OPT(\vec v)]$ such that
every online algorithm has expected social welfare at most
$
  (\rho+\eta)\, \E[\OPT(\vec v)].
$
All of the buyers except the final buyer have i.i.d. XOS valuations.
\end{theorem}

\paragraph{Hypergraph notation and parameters.}
Fix an integer $k\ge2$ and let $N=k^4$ be a second parameter of our input, where the exact
dependence on $k$ is to simplify the asymptotics later. We again denote
our hypergraph as $H=(U,M)$, where $U$ is its vertex set and $M$ is its edge set.
To describe its vertices $U$, for each sequence $h=(h_1, \ldots ,h_k) \in [N]^k$, we construct a partite set
$P_h$ of $k$ distinct vertices, where we label its vertices
as
$
  P_h=\{(h,1),\ldots,(h,k)\}.
$
Our hypergraph thus has $N^k$ partite sets, each with $k$ vertices,
and so $U = \cup_{h \in [N]^k} P_h$, where $|U| = k N^k$. The edges
of $H$ contain exactly one vertex from every partite set. That is,
\[
  M=\{e\subseteq U:|e\cap P_h|=1\text{ for every }h\in[N]^k\},
  \qquad m=|M|=k^{N^k},
\]
so $H$ is a complete multipartite hypergraph. We note that the stars $\delta_{H}(r)$ for $r \in U$ of this hypergraph form the product partition system used
in~\cite[proof of Theorem~5.3]{feige1998threshold}. Finally, it will be convenient
to think of $[N]$ as a collection of $N$ distinct \textit{colours}, and label
the vertices of $U$ using a \textit{vertex colouring function} $\chi: U \rightarrow [N]$. Specifically,
for each $h=(h_1, \ldots ,h_k) \in [N]^k$ and its partite set $P_h=\{(h,1),\ldots,(h,k)\}$, we set
\[
\chi((h,i)) := h_i, \quad \text{for each $i=1, \ldots, k$.}
\]
That is, the $i^{th}$ vertex $(h,i)$ of $P_h$ receives the $i^{th}$ colour $h_i$ of $h=(h_1, \ldots ,h_k)$. This defines $\chi$ on all of $U$, since $U$ is the disjoint union
of all the partite sets -- i.e., $U= \cup_{h \in [N]^k} P_h$.

\paragraph{Defining the online allocation input.}
We next describe our online allocation input, assuming we have already
constructed $H$ for a fixed value of $k$. Our input has $k+1$ buyers,
and the items of the input are again the edges of $H=(U,M)$; that is, we have
$m=|M|$, and each buyer $i\in[k+1]$ is allocated a bundle/subset
$S_i\subseteq M$ of hyperedges of $H$.

The first $k$ arriving \textit{early} buyers are once again i.i.d.
However, now their types are the colours in $[N]$. Specifically, for each buyer $i\in[k]$,
let $\typeset_i=[N]$, with
\begin{equation*}
\renewcommand{\arraystretch}{1.25}
\begin{array}{c@{\qquad}c@{\qquad}c}
  \text{type}&\text{valuation on }S\subseteq M&\text{probability}\\\hline
  t\in[N]&v_{i,t}(S)=\displaystyle\max_{\substack{r\in U:\\\chi(r)=t}}
      |S\cap\delta_H(r)|&\typeprob_{i,t}=1/N.
\end{array}
\end{equation*}
In other words, the type $t$ specifies which stars $\delta_{H}(r)$ for $r \in U$ the buyer may use -- any vertex $r \in U$ with the matching colour $\chi(r) = t$ is permissible. Then, after selecting such a vertex $r$, the buyer values the edges of the star $\delta_{H}(r)$
additively as in the ex-ante construction. Clearly, each valuation is XOS, since each term in the maximum is additive.

\paragraph{Greedy and the prophet on the early buyers.}
Let's first suppose that the online algorithm is greedy. When processing early buyer $i$, it learns its randomly drawn type $t_i$, and then selects a vertex $r_i \in U$ with $\chi(r_i) = t_i$
which has the most remaining edges available, and
allocates all of these edges to buyer $i$. Since each previously
used partite set has at most $k$ colours, while $N=k^4$, for any fixed online
algorithm its chosen vertices $r_1, \ldots, r_k$ lie in distinct partite sets with probability
tending to one as $k\to\infty$. We make this precise in
\Cref{prop:prophet-distinct-parts}. On such a \textit{typical history},
let $J = \{r_1, \ldots ,r_k\}$ be the vertices chosen by greedy. Then the edges
allocated to the early buyers are
$D=\bigcup_{r\in J}\delta_H(r)=M\setminus E(H-J)$, giving early welfare
\[
  |D|=m-|E(H-J)|
     =m\left[1-\left(1-\frac1k\right)^k\right]
      = (1-1/e+o(1))m, \quad \text{as $k \rightarrow \infty$.}
\]
In contrast, the prophet knows all early types $t_1,\ldots,t_k$ in advance, and can
coordinate the early buyers using the partite set $P_{(t_1,\ldots,t_k)}$.
The $k$ stars $\delta_{H}(r)$ for $r \in P_{(t_1,\ldots,t_k)}$ partition $M$, so the prophet can allocate all of the
edges to the early buyers, receiving welfare $m$. We note
that \textit{any} partite set $P_h$ whose label $h=(h_1, \ldots, h_k)$
has the same multiset of colours as $(t_1,\ldots, t_k)$ suffices for this purpose,
and $h = (t_1, \ldots, t_k)$ is always a valid candidate.

\paragraph{Specifying the final buyer.}
For a normalised, monotone,
subadditive valuation $g$ to be specified, let this buyer have type set
$\typeset_{k+1}=\{0,1\}$, with
\[
  v_{k+1,0}\equiv0,\quad \typeprob_{k+1,0}=1-1/k,
  \qquad
  v_{k+1,1}=k \cdot g,\quad \typeprob_{k+1,1}=1/k.
\]
The final type is drawn independently of the early types. For greedy
on a typical history $J$, the edges $M\setminus D=E(H-J)$ remain available
to the final buyer, so the total conditional expected welfare is
$m-|E(H-J)|+g(E(H-J))$. On the other hand, if buyer $k+1$ has a nonzero
valuation, the prophet can allocate $M$ to it, receiving welfare
$kg(M)$. Otherwise, it can allocate all of the edges to the first $k$
buyers, receiving welfare $m$. This gives expected welfare
$(1-1/k)m+g(M)$, the same benchmark lower bound we had in the ex-ante
case. This leads to the following comparison:
\begin{equation}
\label{eq:prophet-welfare-targets}
  \underbrace{m-|E(H-J)|+g(E(H-J))}_{\text{expected welfare of greedy, given $D$}}
  \qquad\text{and}\qquad
  \underbrace{(1-1/k)m+g(M)}_{\text{prophet welfare lower bound}}.
\end{equation}

The distinction from the ex-ante case is that this comparison uses
vertices $J$ in distinct partite sets. This motivates the following definition
of admissible $k$-vertex subsets.
Call a $k$-vertex set \emph{admissible} if its vertices lie in distinct
partite sets, and write
\[
  \mathcal J=\left\{J'\in\binom Uk:
     |J'\cap P_h|\le1\text{ for every }h\in[N]^k\right\}.
\]
For the constant $\beta = (e-1)^2/e^3$ as before, suppose that we impose
$g(E(H-J'))\le\beta m$ for every $J'\in\mathcal J$, while making
$g(M)$ large. Since $|E(H-J)|/m=(1-1/k)^k\to1/e$ for admissible $J$,
we again aim for the same leading lower bound on $g(M)$ as in \Cref{lem:final_valuation}.
The resulting limiting comparison is once again
\[
  \frac{1-1/e+\beta}{2-3/e^2+2/e^3}=\rho.
\]
Again, we next state a more general version of the required properties of $g$
which will suffice even for an online algorithm which is not greedy,
in which case we may assume without loss it selects $D\subseteq\bigcup_{r\in J}\delta_H(r)$.
The restriction $J\in\mathcal J$ will hold on typical histories;
the bound $g(S)\le|S|$ will control the remaining histories.
The following analogue of \Cref{lem:final_valuation} specifies the desirable properties of $g$;
its construction is deferred to \Cref{subsec:prophet-cover}.

\begin{lemma}
\label[lemma]{lem:prophet-final-valuation}
For every $k\ge2$, there is a normalised, monotone, subadditive valuation
$g:2^M\to\mathbb R_{\ge0}$, with $g(S)\le|S|$ for every $S\subseteq M$,
such that, for every $J\in\mathcal J$ and
$D\subseteq\bigcup_{r\in J}\delta_H(r)$,
\begin{equation}
\label{eq:prophet-key}
  |D|+g(M\setminus D)
  \le m\left(1-\frac2{e^2}+\frac1{e^3}+\frac1{2k}\right).
\end{equation}
Moreover,
\begin{equation}
\label{eq:prophet-g-lower}
  g(M)\ge m\left(1-\frac3{e^2}+\frac2{e^3}-\frac6k\right).
\end{equation}
The same valuation $g$ satisfies these bounds for every permitted $J,D$
and is chosen before the buyer types are drawn.
\end{lemma}

\subsection{Deriving the upper bound from the valuation lemma}
\label{subsec:prophet-derivation}

\begin{proposition}[Distinct partite sets for online choices]
\label[proposition]{prop:prophet-distinct-parts}
For each $i\in[k]$, let $t_i$ be the random type of buyer $i$,
and suppose $r_i$ is a vertex of colour $t_i$ chosen
using only $t_1,\ldots,t_i$ and any independent algorithmic randomness.
Then, $r_1,\ldots,r_k$ lie in distinct partite sets with probability at least
$1-1/(2k)$.
\end{proposition}
\begin{proof}
For each $i\in[k]$, let $P_i$ be the partite set containing $r_i$. For
$i=2,\ldots,k$, define the event
\[
  \mathcal E_i=\{P_i=P_j\text{ for some }j<i\}.
\]
Thus the chosen vertices lie in distinct partite sets exactly when none of
the events $\mathcal E_2,\ldots,\mathcal E_k$ occurs. Fix $i\in\{2,\ldots,k\}$ and condition on the history
$\mathcal H_{i-1}$ before buyer $i$, recording the earlier types,
chosen vertices, and algorithmic randomness used so far. This history
determines the set of colours in the previously chosen partite sets,
\[
  C_{i-1}=\bigcup_{j<i}\{\chi(r):r\in P_j\}.
\]
Each partite set contains $k$ vertices, so $|C_{i-1}|\le k(i-1)$.
If $\mathcal E_i$ occurs, then $r_i$ belongs to a previously chosen
partite set. Since $\chi(r_i)=t_i$, this implies $t_i\in C_{i-1}$.
Moreover, $t_i$ is independent of $\mathcal H_{i-1}$ and uniform on
$[N]$. Therefore,
\[
  \Pr[\mathcal E_i\mid\mathcal H_{i-1}]
  \le\Pr[t_i\in C_{i-1}\mid\mathcal H_{i-1}]
  =\frac{|C_{i-1}|}{N}
  \le\frac{k(i-1)}N.
\]
Averaging over $\mathcal H_{i-1}$ and applying a union bound gives
\[
\begin{aligned}
  \Pr\!\left[\bigcup_{i=2}^k\mathcal E_i\right]
  &\le\sum_{i=2}^k\Pr[\mathcal E_i]
   \le\sum_{i=2}^k\frac{k(i-1)}N\\
  &=\frac{k^2(k-1)}{2N}<\frac1{2k},
\end{aligned}
\]
where the last inequality uses $N=k^4$. Taking complements proves
the claim.
\end{proof}

\begin{proof}[Proof of \Cref{thm:prophet-extension} using
\Cref{lem:prophet-final-valuation}]
Fix $k\ge2$ and choose $g$ from the lemma. This completes the input.
Let us now fix an online algorithm, whose value on a particular instantiation
of the valuation functions $\vec v$ we denote by $\ALG(\vec v)$.
Without loss of generality, we may assume
that each early buyer $i$ receives only edges from a single star
$\delta_H(r_i)$, where $\chi(r_i)=t_i$ and $r_i$ is chosen when $i$ arrives.

Let $\mathcal H_k$ be the early history, recording the types, allocated
bundles $S_1,\ldots,S_k$, chosen vertices, and algorithmic randomness.
Put $D=\bigcup_{i=1}^kS_i$. Since every allocated edge contributes one
unit to its recipient's value, the total early welfare is $|D|$.
Independence of the final type and monotonicity therefore give
\[
  \E[\ALG(\vec v)\mid\mathcal H_k]\le |D|+g(M\setminus D).
\]

When the chosen vertices lie in distinct partite sets, their set belongs to
$\mathcal J$, so \eqref{eq:prophet-key} applies. On every other history,
the bound $g(S)\le|S|$ gives $|D|+g(M\setminus D)\le m$.
Combining these bounds with \Cref{prop:prophet-distinct-parts} yields
\begin{equation}
\label{eq:prophet-online}
  \E[\ALG(\vec v)]
  \le m\left(1-\frac2{e^2}+\frac1{e^3}+\frac1k\right).
\end{equation}
For the realised early types $h=(t_1,\ldots,t_k)$, allocating
$\delta_H((h,i))$ to buyer $i$ gives total welfare $m$: these stars
partition $M$, even when some types repeat. If the final buyer has
zero valuation, use this allocation; otherwise give all of $M$ to
the final buyer. Thus
\begin{equation}
\label{eq:prophet-benchmark}
  \E[\OPT(\vec v)]\ge(1-1/k)m+g(M)
  \ge m\left(2-\frac3{e^2}+\frac2{e^3}-\frac7k\right).
\end{equation}
For all sufficiently large $k$, the last expression is positive, and as $k \rightarrow \infty$,
\[
  \frac{\E[\ALG(\vec v)]}{\E[\OPT(\vec v)]}
  \le\frac{1-2e^{-2}+e^{-3}+1/k}
           {2-3e^{-2}+2e^{-3}-7/k}
  \longrightarrow\frac{e^3-2e+1}{2e^3-3e+2}=\rho.
\]
Choosing a sufficiently large finite $k$ proves the theorem.
\end{proof}

\subsection{Constructing the subadditive valuation}
\label{subsec:prophet-cover}

Fix $k\ge2$ and set
\[
  \beta=\frac{(e-1)^2}{e^3}=\frac1e(1-e^{-1})^2.
\]
We present the construction for this optimal choice of $\beta$, as in
\Cref{subsec:exante-two-step-g}. The identities
\[
  1-\frac1e+\beta=1-\frac2{e^2}+\frac1{e^3},
  \qquad
  (1-e^{-1})^2+2\beta=1-\frac3{e^2}+\frac2{e^3}
\]
identify the leading terms in \eqref{eq:prophet-key} and
\eqref{eq:prophet-g-lower}, respectively.

\paragraph{Motivation from the early allocations.}
As in the theorem proof, assume each early buyer receives only edges
from a single star $\delta_H(r_i)$, where $\chi(r_i)=t_i$.
On a history where these vertices lie in distinct partite sets, let
$J=\{r_1,\ldots,r_k\}\in\mathcal J$, and let $D$ be the union of the
early allocations. Every edge in $D$ meets $J$, so the remaining bundle
consists of the entire edge set $E(H-J)$ together with the unallocated
edges meeting $J$. Suppose now that we force $g$ to be subadditive and
satisfy:
\begin{equation}
\label{eq:prophet-motivated-constraints}
  g(E(H-J'))\le\beta m\quad\text{for all }J'\in\mathcal J,
  \qquad g(\{e\})\le1\quad\text{for all }e\in M.
\end{equation}
The only change from \eqref{eqn:motivated_def_of_g} is that the bulk
constraints are imposed only for admissible $J'$. Here the first
requirement was previously motivated in terms of bounding greedy.
The second requirement ensures that the same upper bound applies
when some edges meeting $J$ are left unallocated. Specifically, since
$D\subseteq\bigcup_{r\in J}\delta_H(r)$,
\begin{align}
  |D|+g(M\setminus D)
  &\le |D|+g(E(H-J))+g((M\setminus D)\setminus E(H-J))\notag\\
  &\le |D|+\beta m+|(M\setminus D)\setminus E(H-J)|\notag\\
  &=\beta m+m-|E(H-J)|.
  \label{eq:prophet-motivated-bound}
\end{align}
Here the first inequality uses subadditivity, the second applies
\eqref{eq:prophet-motivated-constraints}, and the final equality uses
that $D$ and $E(H-J)$ are disjoint. Thus we recover the same upper
bound obtained for greedy from \eqref{eq:prophet-welfare-targets}.
We will show $|E(H-J)|/m\ge e^{-1}-1/(2k)$ in the formal proof of
\Cref{prop:prophet-residual}. Applied to
\eqref{eq:prophet-motivated-bound}, this gives \eqref{eq:prophet-key}.

As before, we want $g(M)$ to be large for
\eqref{eq:prophet-g-lower}, and so we choose $g$ to be the
pointwise largest normalised, monotone, subadditive valuation
satisfying \eqref{eq:prophet-motivated-constraints},
which is realised by the minimum-cost covering valuation defined below.
We will then argue that $g(M)$ is sufficiently large, thereby allowing us to prove
\eqref{eq:prophet-g-lower}.

\paragraph{The covering pieces and the definition of $g$.}
For every admissible $k$-vertex set $J\subseteq U$, allow the edge set
$E(H-J)$ as a \emph{bulk covering piece} of cost $\beta m$. Also allow
every singleton edge $\{e\}$ as a \emph{singleton piece} of cost one:
\[
\renewcommand{\arraystretch}{1.2}
\begin{array}{c@{\qquad}c}
  \text{edges covered}&\text{cost}\\\hline
  E(H-J),\quad J\in\mathcal J&\beta m\\
  \{e\},\quad e\in M&1.
\end{array}
\]
For $S\subseteq M$, define $g(S)$ as the minimum cost of pieces whose
union contains $S$. Extra edges outside $S$ may also be covered, but
each edge of $S$ must belong to at least one selected piece. These costs
define the valuation, and we can equivalently state it as follows:
\begin{equation}
\label{eq:prophet-g}
  g(S)=\min_{\substack{q\in\mathbb Z_{\ge0}\\
                       J_1,\ldots,J_q\in\mathcal J}}
       \left\{q\beta m+
       \left|S\setminus\bigcup_{\ell=1}^q E(H-J_\ell)\right|\right\}.
\end{equation}
Here $q$ counts only bulk pieces. Once they are fixed, every edge of $S$
outside their union is covered by its singleton piece. For $q=0$, the
cost is $|S|$. As in \Cref{prop:two-step-residual}, this covering
valuation is normalised, monotone, and subadditive, and singleton
covers give $g(S)\le|S|$.

\begin{proposition}[The residual bound]
\label[proposition]{prop:prophet-residual}
The valuation in \eqref{eq:prophet-g} satisfies \eqref{eq:prophet-key}.
\end{proposition}
\begin{proof}
For $J\in\mathcal J$, independent choices in its $k$ distinct partite sets give
\[
  |E(H-J)|=m\left(1-\frac1k\right)^k.
\]
Exactly as in \Cref{prop:two-step-residual}, one bulk piece $E(H-J)$
and singletons for all other remaining edges give
\[
  |D|+g(M\setminus D)
  \le\beta m+m-|E(H-J)|
  =m\left[\beta+1-\left(1-\frac1k\right)^k\right].
\]
The elementary inequality
$(1-1/k)^{k-1}=(1+1/(k-1))^{-(k-1)}\ge e^{-1}$ implies
\[
  0\le e^{-1}-\left(1-\frac1k\right)^k
  \le\frac1{ek}<\frac1{2k}.
\]
Substituting $1-e^{-1}+\beta=1-2e^{-2}+e^{-3}$ proves the claim.
\end{proof}

\paragraph{The uncovered-edge estimate.}
As in \Cref{prop:two-step-undersampling,prop:two-step-uncovered}, we
first compare a uniform edge with an independently sampled vertex set,
and then apply FKG. For fixed bulk pieces
$E(H-J_1),\ldots,E(H-J_q)$,
whether an edge is uncovered depends only on its intersection with
$W=\bigcup_{\ell=1}^qJ_\ell$. It will therefore be convenient
to sample only vertices of $W$.
Since each $J_\ell$ meets a partite set at most once, each partite set contains at
most $q$ vertices of $W$; this controls the error in the coupling below.

\begin{proposition}
\label[proposition]{prop:prophet-independent-comparison}
Let $q\ge1$, let $J_1,\ldots,J_q\in\mathcal J$, and put
$W=\bigcup_{\ell=1}^qJ_\ell$. Let $X\subseteq W$ include each vertex
independently with probability $1/k$. There is a coupling of $X$ with
a uniformly random edge $e\in M$ such that
\[
  \Pr[X\subseteq e]\ge1-\frac{q(q-1)}{2k}.
\]
Consequently, for every increasing family $\mathcal F\subseteq2^W$,
\[
  \Pr[e\cap W\in\mathcal F]
  \ge\Pr[X\in\mathcal F]-\frac{q(q-1)}{2k}.
\]
Here increasing means that $A\in\mathcal F$ and
$A\subseteq B\subseteq W$ imply $B\in\mathcal F$.
\end{proposition}
\begin{proof}
For each partite set $P$, put $s_P=|W\cap P|$. Admissibility gives
$s_P\le q$, and $\sum_Ps_P=|W|\le qk$. We construct the coupling
independently in each partite set, starting with the sampled set $X$.

For a partite set with $s_P=0$, choose a uniform vertex for $e$. Now fix a
partite set $P$ with $s=s_P\ge1$. If $X\cap P\ne\varnothing$, retain one
uniformly chosen vertex of $X\cap P$. By symmetry, each vertex of
$W\cap P$ is retained in this step with unconditional probability
\[
  \alpha=\frac{1-(1-1/k)^s}{s}\le\frac1k,
\]
where the inequality follows from the union bound.
When $X\cap P=\varnothing$, choose a vertex $v\in P$ with conditional
probability
\[
  \Pr[v\in e\mid X\cap P=\varnothing]
  =\begin{cases}
    \displaystyle\frac{1/k-\alpha}{(1-1/k)^s},
       &v\in W\cap P,\\[6pt]
    \displaystyle\frac{1/k}{(1-1/k)^s},
       &v\in P\setminus W.
  \end{cases}
\]
These probabilities are nonnegative and sum to one, since their
numerators sum to $1-s\alpha=(1-1/k)^s$. Thus each vertex of $P$
is chosen with unconditional probability $1/k$. The choices in
different partite sets are independent, so the resulting $e$ is a uniform
edge of $H$.

Whenever $|X\cap P|\le1$ for every partite set $P$, the construction retains
every vertex of $X$, so $X\subseteq e$. A union bound over pairs of
sampled vertices in the same partite set therefore gives
\[
\begin{aligned}
  \Pr[X\nsubseteq e]
  &\le\sum_P\Pr[|X\cap P|\ge2]
   \le\frac1{k^2}\sum_P\binom{s_P}{2}\\
  &\le\frac{q-1}{2k^2}\sum_Ps_P
   \le\frac{q(q-1)}{2k}.
\end{aligned}
\]
Finally, if $X\in\mathcal F$ and $X\subseteq e$, then
$X\subseteq e\cap W$ and hence $e\cap W\in\mathcal F$.
Subtracting the probability that containment fails proves the
comparison for increasing families.
\end{proof}

\begin{proposition}
\label[proposition]{prop:prophet-uncovered}
For every $q\ge1$ and $J_1,\ldots,J_q\in\mathcal J$, 
\begin{equation}
\label{eq:prophet-uncovered}
  \frac1m\left|M\setminus\bigcup_{\ell=1}^qE(H-J_\ell)\right|
  \ge(1-e^{-1})^q-\frac{q(q-1)}{2k}.
\end{equation}
\end{proposition}
\begin{remark}
By directly analysing a uniformly random edge $e \in M$,
one can prove a strengthened version
of \eqref{eq:prophet-uncovered} whose error bound does not depend on $q$. However, for our purposes the dependence on $q$ is allowable, and so we instead follow the FKG approach of \Cref{prop:two-step-uncovered} for consistency.
\end{remark}
\begin{proof}[Proof of \Cref{prop:prophet-uncovered}]
Put $W=\bigcup_{\ell=1}^qJ_\ell$, and consider the increasing family
\[
  \mathcal F=\left\{S\subseteq W:
     S\cap J_\ell\ne\varnothing\text{ for every }\ell\in[q]\right\}.
\]
An edge is uncovered by all the bulk pieces exactly when it meets
every $J_\ell$. Thus, for a uniform edge $e\in M$ and the independent
sample $X\subseteq W$ from \Cref{prop:prophet-independent-comparison},
\[
\begin{aligned}
  \frac1m\left|M\setminus\bigcup_{\ell=1}^qE(H-J_\ell)\right|
  &=\Pr[e\cap W\in\mathcal F]\\
  &\ge\Pr[X\in\mathcal F]-\frac{q(q-1)}{2k}.
\end{aligned}
\]
Under the independent law of $X$, the events
$\{X\cap J_\ell\ne\varnothing\}$ are increasing, and each has
probability $1-(1-1/k)^k$. The product-measure case of FKG
\cite[Proposition~1]{exante-fkg1971} therefore gives
\[
  \Pr[X\in\mathcal F]
  \ge\prod_{\ell=1}^q\Pr[X\cap J_\ell\ne\varnothing]
  =\left[1-\left(1-\frac1k\right)^k\right]^q
  \ge(1-e^{-1})^q.
\]
Combining the two inequalities proves the proposition.
\end{proof}

\begin{proposition}[Full-set bound]
\label[proposition]{prop:prophet-full-value}
The valuation in \eqref{eq:prophet-g} satisfies \eqref{eq:prophet-g-lower}.
\end{proposition}
\begin{proof}
Consider an arbitrary cover of $M$ specified by $q$ bulk pieces $E(H-J_1), \dots , E(H-J_q)$ defined via $k$-vertex subsets
$J_1, \ldots , J_q$, and singleton pieces for the remaining edges $M \setminus \bigcup_{\ell=1}^{q} E(H-J_{\ell})$. For $1\le q\le4$, \Cref{prop:prophet-uncovered} and
the minimisation already established in \eqref{eq:two-step-cost-min}
allow us to lower bound its cost $C$ normalised by $m$ as
\[
  \frac{C}m
  \ge q\beta+(1-e^{-1})^q-\frac{q(q-1)}{2k}
  \ge 1-\frac3{e^2}+\frac2{e^3}-\frac6k.
\]
For $q\ge5$, the bulk pieces alone suffice, since
\[
  5\beta-\left(1-\frac3{e^2}+\frac2{e^3}\right)
  =(1-e^{-1})^2\left(\frac3e-1\right)>0.
\]
For $q=0$, the cost is $m$. Thus every cover satisfies the required
bound, uniformly over the admissible vertex sets. Minimising over
covers proves the proposition.
\end{proof}

\begin{proof}[Proof of \Cref{lem:prophet-final-valuation}]
Use the covering valuation in \eqref{eq:prophet-g}. Its valuation
properties and the bound $g(S)\le|S|$ follow from the covering
definition. \Cref{prop:prophet-residual,prop:prophet-full-value}
establish the two required inequalities.
\end{proof}

\section{Upper Bound of $1/2$ for IID Subadditive Valuations}
\label{sec:iid-subadditive-upper-bound}

In this appendix, we prove that, in the i.i.d.\ setting with subadditive
valuations, the competitive ratio of any online algorithm against the
prophet benchmark is at most $1/2$. The proof combines the i.i.d.\
common-partition construction of Esfandiari and
Hajiaghayi~\cite[Section~9]{esfandiari2026prophetsecretarymatroidsxos}
with the subadditive valuation of Dobzinski, Nisan, and
Schapira~\cite[proof of Theorem~4.1]{Dobzinski2010approxalgos}, scaled by $1/2$.
We use the hypergraph terminology of \Cref{sec:exante-two-step} and
Appendix~\ref{sec:prophet-extension}.

\begin{theorem}
\label{thm:iid-subadditive-upper-bound}
For the prophet benchmark with subadditive valuations and i.i.d.\ buyers,
no online algorithm can attain a competitive ratio greater than $1/2$.
\end{theorem}

\begin{proof}
Fix $n\ge 2$ buyers and let $N\ge 2$ be the number of colours. As in
Appendix~\ref{sec:prophet-extension}, consider the complete multipartite
hypergraph $H=(U,M)$ with partite sets
\[
    P_h=\{(h,1),\ldots,(h,n)\},\qquad h\in[N]^n,
    \qquad U=\bigcup_{h\in[N]^n}P_h.
\]
Every edge contains exactly one vertex from each partite set, and all such
choices are allowed. Give vertex $(h,j)$ colour $\chi((h,j))=h_j$.
The items are the edges in $M$, and
$\delta_H(r)=\{e\in M:r\in e\}$ denotes the star of vertex $r$.

The buyers' types are independent uniform colours. Specifically, for each
buyer $i\in[n]$, let $\typeset_i=[N]$, with $\typeprob_{i,t}=1/N$ for each
$t\in[N]$, and define
\[
v_{i,t}(S)=
\begin{cases}
0, & S=\varnothing,\\
1, & \delta_H(r)\subseteq S
     \text{ for some }r\in U\text{ with }\chi(r)=t,\\
1/2, & \text{otherwise}.
\end{cases}
\]
These valuations are normalised and monotone. They are also subadditive:
each nonempty bundle has value at least $1/2$, and every bundle has value
at most $1$.

Next, consider any realised profile of colours $h=(t_1,\ldots,t_n)$.
The stars $\delta_H((h,i))$, $i\in[n]$, partition $M$, and the prophet can
allocate $\delta_H((h,i))$ to buyer $i$, giving each buyer value $1$.
Since no buyer can receive value greater than $1$, we have
$\OPT(\vec v)=n$ for every realisation, including those with repeated
colours.

Lastly, fix an online algorithm. Let $\tau$ be the first buyer receiving
value $1$, with $\tau=\infty$ if there is no such buyer. For each
$i\in[n]$, condition on a history through buyer $i$ for which $\tau=i$,
including all algorithmic randomness used so far. Using only this
history, choose a vertex $r\in P_{\hat h}$ of colour $t_i$ whose star is
contained in buyer $i$'s bundle, for some $\hat h\in[N]^n$.

Stars of vertices in distinct partite sets intersect, since an edge can
contain both vertices. Since the allocated bundles are disjoint, any
later buyer receiving value $1$ must receive a bundle containing the star
of a vertex in $P_{\hat h}$. In particular, its colour must belong to
$\{\hat h_1,\ldots,\hat h_n\}$.
Conditional on the history through buyer $i$, each future colour is still
uniform on $[N]$, so this event has probability at most $n/N$.
Each later buyer's conditional expected value is therefore at most
$1/2+n/(2N)$. The algorithm's total conditional expected welfare is at most
\[
    \frac{i-1}{2}+1+\frac{n-i}{2}+\frac{n(n-i)}{2N}
    \le 1+\frac n2+\frac{n^2}{2N}.
\]
If $\tau=\infty$, its welfare is at most $n/2$. Averaging over these
possibilities gives
\[
    \E[\ALG(\vec v)]\le 1+\frac n2+\frac{n^2}{2N}.
\]
Taking $N=n^3$ and using $\E[\OPT(\vec v)]=n$, we obtain
\[
    \frac{\E[\ALG(\vec v)]}{\E[\OPT(\vec v)]}
    \le \frac12+\frac1n+\frac{1}{2n^2}
    \longrightarrow\frac12
    \qquad\text{as }n\to\infty.
\]
This proves the theorem.
\end{proof}

\end{document}